\documentclass[twocolumn]{aastex62}
\usepackage{amsmath}
\usepackage{longtable, booktabs, threeparttablex}

\newcommand{\avg}[1]{\left\langle #1 \right\rangle}
\newcommand{\dd}{\mathrm{d}}
\newcommand{\Msun}{M_\odot}
\newcommand{\Mearth}{M_\oplus}
\newcommand{\Heff}{H_r}
\newcommand{\Kcomp}{\mathrm{K}}
\newcommand{\Ecomp}{\mathrm{E}}

\graphicspath{{./}}

\shorttitle{Dynamical Excitation of the Cold Classical Kuiper Belt}
\shortauthors{Siraj, Chyba, \& Tremaine}

\begin{document}

\title{Dynamical Excitation of the Cold Classical Kuiper Belt}

\email{siraj@princeton.edu}

\author{Amir Siraj}
\affil{Department of Astrophysical Sciences, Princeton University, 4 Ivy Lane, Princeton, NJ 08544, USA}

\author{Christopher F. Chyba}
\affil{Department of Astrophysical Sciences, Princeton University, 4 Ivy Lane, Princeton, NJ 08544, USA}
\affil{School of Public and International Affairs, Princeton University, 20 Prospect Avenue, Princeton, NJ 08544, USA}

\author{Scott Tremaine}
\affil{School of Natural Sciences, Institute for Advanced Study, Princeton, NJ 08540, USA}

\begin{abstract}

The cold classical Kuiper belt (CCKB) is the solar system's most dynamically pristine population, yet it carries a residual velocity dispersion that standard mechanisms do not readily explain. Its free eccentricities and inclinations are well approximated by Rayleigh distributions with modes $\sigma_e \simeq 0.05$ and $\sigma_i \simeq 1.7^\circ$, and $\sigma_e$ grows by a factor of $\simeq 2.5$ across $42-47$~AU while $\sigma_i$ remains flat. Self-stirring, stirring by the hot classical population, and excitation inherited at formation all fall short by an order of magnitude or more, and Neptune-migration histories achieve the observed level but have not been shown to produce the observed outward growth of $\sigma_e$. We show that a planet with mass $m_p \sim 1-4\,\Mearth$, semimajor axis $a_p \sim 50-70$~AU, perihelion just inside or just outside the cold belt, inclination $i_p \lesssim 30^\circ$, and a residence time $\sim 10-100$~Myr can reproduce the observed dispersions. A single such planet produces the level, the Rayleigh shape, and the radial $\sigma_e$ gradient, the last being the fingerprint of a spatially localized perturber. The favored configuration, with perihelion just outside the belt, stirs the cold belt most strongly near its outer edge and imposes an eccentricity ceiling. If the belt once extended farther, the same configuration could truncate it near $47$~AU, where the observed edge lacks a widely accepted explanation. Such a planet could have had its perihelion raised onto a detached orbit, as proposed for several distant-planet candidates, or been ejected. The CCKB's excitation and outer edge are natural byproducts of a phase the early solar system plausibly passed through.

\end{abstract}


\section{Introduction}
\label{sec:intro}

The cold classical Kuiper belt (CCKB) is the dynamically quietest substructure of the trans-Neptunian region. Confined to a narrow annulus at semimajor axes $a \sim 42-47$~AU, the CCKB carries a distinctive set of physical signatures: low eccentricities and inclinations, uniformly red surface colors, a steep size distribution, and a high fraction of wide, equal-size binaries \citep{2000Natur.407..979T, 2001AJ....121.2804B, 2008Icar..194..758N, 2009Icar..201..284B, 2014ApJ...782..100F, 2019Icar..331...49N, 2021ApJ...920L..28K, 2023ApJ...947L...4P}. About $30\%$ of cold classicals are resolved, nearly equal-size binaries, whereas only one of the $42$ hot classicals (classical objects with inclinations above a few degrees, which overlap the cold belt in semimajor axis) observed by \citet{2008Icar..194..758N} is binary, and the size distribution of the cold classicals is steeper at the bright end \citep{2014ApJ...782..100F}. The survival of its fragile binaries and the homogeneity of its surface properties argue that the population formed in situ and has not been scattered by Neptune or otherwise violently perturbed \citep{2010ApJ...722L.204P, 2011ApJ...738...13B, 2012ApJ...746..171W, 2019Icar..331...49N}.

\begin{figure}
\centering
\includegraphics[width=\columnwidth]{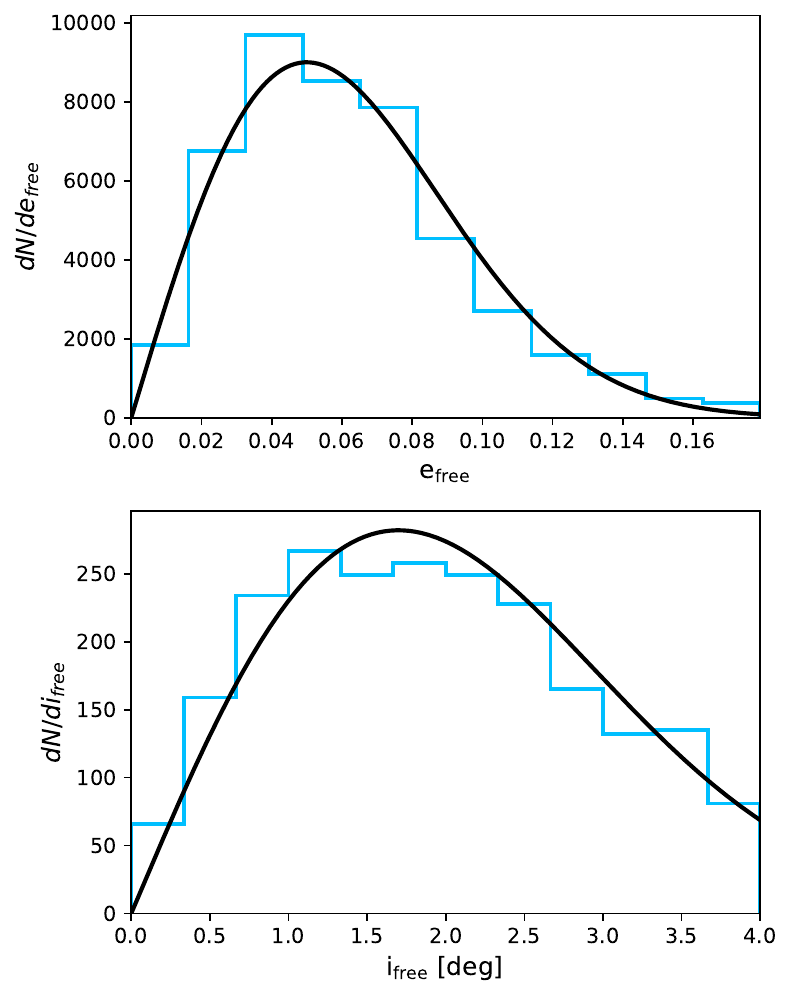}
\caption{Free eccentricities (top) and free inclinations (bottom) of the $N = 741$ cold classical KBOs of our sample (blue), with Rayleigh distributions (black) overlaid; the inclination distribution is truncated at the $i < 4^\circ$ selection edge. The curves are drawn with modes $\sigma_e = 0.05$ and $\sigma_i = 1.7^\circ$.}
\label{fig:rayleigh}
\end{figure}

\begin{figure}
\centering
\includegraphics[width=\linewidth]{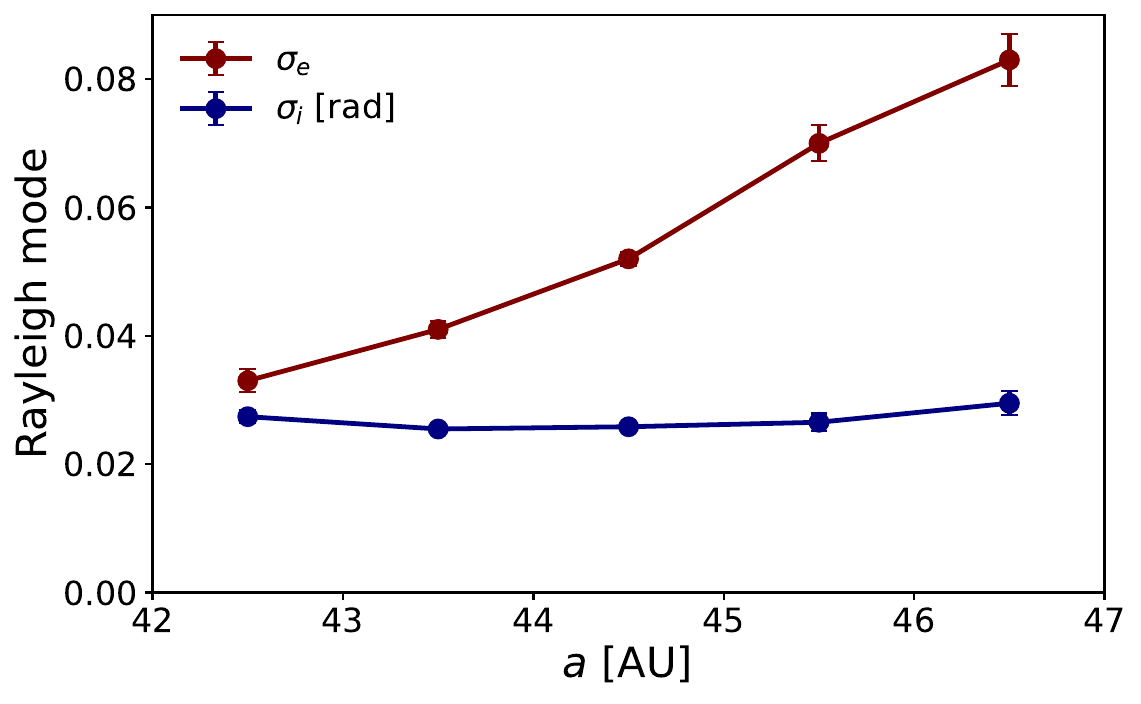}
\caption{Modes of maximum-likelihood Rayleigh fits to the free eccentricities (red) and free inclinations (blue, in radians) of the cold classical sample, in five $1$-AU bins of semimajor axis, with $1\sigma$ bootstrap uncertainties. $\sigma_e$ and $\sigma_i$ are comparable at the belt's inner edge; $\sigma_e$ rises outward by a factor of $2.5$ while $\sigma_i$ remains essentially flat.}
\label{fig:obs_sigma}
\end{figure}

Yet the CCKB is not entirely cold. Throughout this paper we use a sample of $N = 741$ cold classical Kuiper belt objects (CCKBOs): those with free inclination $i < 4^\circ$ and barycentric semimajor axis $42 \le a \le 47$~AU among the $1650$ classical objects of \citet{2024RNAAS...8...36V}, a class that excludes scattering orbits and resonant orbits, namely those librating in one of Neptune's mean-motion resonances, including the $5{:}3$, $7{:}4$, and $9{:}5$ within $42-47$~AU, with the free elements computed by \citet{2025ApJ...994L..36S}, hereafter SCT25. The sample's free eccentricities and free inclinations, the residuals that remain after the secular forced components are removed, are both well described by Rayleigh distributions \citep{2001AJ....121.2804B} with modes $\sigma_i \simeq 1.7^\circ$ and $\sigma_e \simeq 0.05$, as illustrated in Figure~\ref{fig:rayleigh}. They clearly show that $\sigma_e$ grows monotonically from $\simeq 0.03$ near the inner edge of the belt to $\simeq 0.08$ near the outer edge, while $\sigma_i$ remains essentially constant at $1.5-1.7^\circ$ (see Figure~\ref{fig:obs_sigma}). The outward growth of $\sigma_e$ is not a signature of dynamical instability near the outer edge of the belt, since, at these eccentricities, the $42-47$~AU annulus is well inside the long-term stability boundary of the outer solar system \citep{1995AJ....110.3073D, 2002AJ....124.1221K, 2005EM&P...97..107L, 2011ApJ...736...11V, 2021ARA&A..59..203G} and is dynamically quiet on Gyr timescales. The origin of the dispersions and, especially, of their radial structure is an open question. The widths we fit in Section~\ref{sec:nbody} are not inflated by the hot classicals: a fit of a cold and a hot component to the free inclinations of the $1342$ of the $1650$ classical objects that lie at $42-47$~AU, with no inclination cut, gives a cold width of $1.5-1.7^\circ$, depending on the assumed shape of the hot distribution, consistent with our per-bin widths of $1.46-1.69^\circ$ (Equation~\ref{eq:sigma_i_obs}), and indicates that hot objects make up $3.5-18\%$ of our sample. With a Rice, Weibull, or generalized Lorentzian cold component instead of a Rayleigh \citep{2010AJ....140..350G}, the cold mode lies between $1.4^\circ$ and $1.7^\circ$.

Several mechanisms for exciting the inclinations and eccentricities have been proposed. (i) The CCKB hosts a size distribution extending to dwarf-planet scales, so gravitational self-stirring among the planetesimals has been invoked to account for the observed $\sigma_i \simeq 1.7^\circ$ via the escape-velocity relation $\sigma_i \sim v_{\rm esc}/v_K$ for $D \sim 300$~km bodies at $a \sim 45$~AU, where $v_K$ is the local Keplerian circular speed \citep{2020AJ....159..101B}. (ii) The hot classical population overlaps with the cold belt and is more massive (by a factor of $\sim 6$, with each mass uncertain by a factor of $\sim 3$; \citealp{2023ApJ...947L...4P}), so close encounters between hot and cold bodies have been proposed as a source of dispersion growth \citep{2023ApJ...947L...4P, 2025NatAs...9...75C}, with the past hot-population density and mass possibly larger than the present. (iii) The CCKB could also be born warm. Collapse via the streaming instability in the late, gas-poor phase of the protoplanetary disk gives planetesimals an inherited vertical scale height \citep[hereafter LC25]{2025ApJ...995..214L}, and the vertical shear instability can additionally buckle the settled particle layer \citep{2025A&A...694A..57S}. (iv) Neptune itself can excite the belt through several channels: sweeping of secular and mean-motion resonances during migration, steady secular forcing on a post-migration orbit, or impulsive inclination kicks during a late giant-planet instability followed by dynamical-friction damping by the residual planetesimal disk \citep{2011ApJ...738...13B, 2011ApJ...742L..22N, 2015AJ....150...68N}. (v) Finally, the temporary presence of an additional planet in the outer solar system, which heats the belt by close encounters, has been invoked to explain several other outer-solar-system structures \citep{2022ApJ...938L..23H, 2025ApJ...978..139S, 2025MNRAS.543L..27S}.

In this work, we evaluate each of these mechanisms in turn. In Section~\ref{sec:selfstir} we evaluate self-stirring by the CCKB itself, in Section~\ref{sec:hotstir} we evaluate stirring by the hot classical population, and in Section~\ref{sec:born} we evaluate primordial excitation at formation. In Section~\ref{sec:neptune} we evaluate possible excitation by Neptune. In Section~\ref{sec:nbody} we map out the range of additional-planet parameters that can produce the observed excitation using a $2100$-run $N$-body grid. In Section~\ref{sec:discussion} we discuss the implications of our results and predictions for the Vera C.\ Rubin Observatory's Legacy Survey of Space and Time (LSST; \citealp{2019ApJ...873..111I}).

\section{Self-Stirring}
\label{sec:selfstir}

The CCKB extends to $D \sim 300$~km dwarf-planet-scale bodies \citep{2021ApJ...920L..28K}, large enough that gravitational scattering among the largest planetesimals is a natural candidate for the observed excitation. \citet{2020AJ....159..101B} argued that self-stirring naturally accounts for $\sigma_i \simeq 1.7^\circ$: for planetesimals of diameter $D \sim 300$~km, comparable to the cold belt's largest known bodies, and the bulk density $\rho = 1000~{\rm kg~m}^{-3}$ adopted below, the escape speed is $v_{\rm esc} = (D/2)\sqrt{(8/3)\pi G\rho} \sim 110$~m~s$^{-1}$. Viscous stirring of a population by its own largest members saturates when the dispersion velocity reaches the escape speed of those members. This is the Safronov-unity condition $\Theta \equiv (v_{\rm esc}/v_{\rm rel})^2 \sim 1$, equivalently the level at which the collision time among the largest bodies becomes comparable to the viscous-stirring time. It gives $\sigma_i \sim v_{\rm esc}/v_K \sim 1.5^\circ$, of order the observed value, but it assumes the system has been stirred long enough to approach this saturation. Whether the present-day CCKB has done so is a quantitative question we now address using the Rayleigh-averaged viscous-stirring and dynamical-friction formalism of \citet{2002Icar..155..436O}, hereafter OSI02, which treats a continuous mass spectrum with surface number density $n_s(m)\,\dd m$ of planetesimals per unit area in the mass interval $\dd m$ at a reference semimajor axis $a_0$ with Keplerian frequency $\Omega = \sqrt{G\Msun/a_0^3}$ and circular speed $v_K = a_0\,\Omega$. For two bodies of masses $m_1$, $m_2$, the mutual Hill parameter is $h_{12} = [(m_1+m_2)/3\Msun]^{1/3}$, and OSI02's Eq.~(13) gives the coupled evolution of the mass-averaged mean-square eccentricity and inclination,
\begin{align}
\label{eq:osi_e}
\frac{\dd\avg{e^2}_{m_1}}{\dd t} &= a_0^2\,\Omega \int n_s(m)\,h_{m_1,m}^4\,\frac{m}{(m_1+m)^2} \nonumber \\
&\quad\times \left[m\,\avg{P_{\rm VS}}\right. \nonumber \\
&\quad\quad \left.{}+ \frac{m\avg{e^2}_m - m_1\avg{e^2}_{m_1}}{\avg{e^2}_{m_1}+\avg{e^2}_m}\,\avg{P_{\rm DF}}\right]\dd m\,, \\
\label{eq:osi_i}
\frac{\dd\avg{i^2}_{m_1}}{\dd t} &= a_0^2\,\Omega \int n_s(m)\,h_{m_1,m}^4\,\frac{m}{(m_1+m)^2} \nonumber \\
&\quad\times \left[m\,\avg{Q_{\rm VS}}\right. \nonumber \\
&\quad\quad \left.{}+ \frac{m\avg{i^2}_m - m_1\avg{i^2}_{m_1}}{\avg{i^2}_{m_1}+\avg{i^2}_m}\,\avg{Q_{\rm DF}}\right]\dd m\,.
\end{align}
The rate coefficients $\avg{P_{\rm VS}}, \avg{Q_{\rm VS}}, \avg{P_{\rm DF}}, \avg{Q_{\rm DF}}$ are the Rayleigh averages of the viscous-stirring and dynamical-friction kernels, evaluated using OSI02's bridging formulas which interpolate smoothly between the shear- and dispersion-dominated regimes (Appendix~\ref{app:osi02}).

The scaling of Equations~(\ref{eq:osi_e})-(\ref{eq:osi_i}) already tells an important part of the story. For a single-mass population of surface density $\Sigma$ and body mass $m = (\pi/6)\rho D^3$, with $n_s = \Sigma/m$ and $h^4 \propto (m/\Msun)^{4/3}$, 
the dispersion-dominated viscous-stirring rate reduces to $\dd i^2/\dd t \propto \Sigma\,m\,\Omega/(\Msun^2\,i^2)$, absorbing the slowly-varying Coulomb logarithm of OSI02's Eq.~(24) into the prefactor.
Integrating yields
\begin{equation}
\label{eq:scaling}
i(t) \propto \bigl(\Sigma\,\rho\,D^3\,t\bigr)^{1/4}
\end{equation}
to leading order, so the inclination is a highly insensitive function of the available mass ($\Sigma\,\rho\,D^3$ must be increased by a factor of 16 to double the stirring outcome). The numerical results that follow come from the full OSI02 integration, which evaluates the Coulomb factor self-consistently and does not rely on this approximation.

We adopt the tapered absolute-magnitude distribution of \citet{2021ApJ...920L..28K} for the cold classicals (their Eq.~1),
\begin{equation}
\label{eq:kavelaars}
\begin{split}
N(<\Heff) = {}& 10^{(3/5)\alpha_{\rm SI}(\Heff - H_o)} \\
&\times \exp\!\bigl[-10^{(3/5)\beta_{\rm SI}(H_B - \Heff)}\bigr]\,,
\end{split}
\end{equation}
convert $\Heff$ to diameter via
\begin{equation}
\Heff = 13.94 - 2.5\log_{10}\!\bigl(p_r\,(D_{\rm km}/2)^2\bigr),
\end{equation}
with albedo $p_r = 0.15$ \citep{2023ApJ...947L...4P}, and adopt a bulk density $\rho = 1000~{\rm kg~m}^{-3}$, matching the value used by \citet{2023ApJ...947L...4P}. We use the \citet{2021ApJ...920L..28K} maximum-likelihood fit values $\alpha_{\rm SI} = 0.66$ (so that the small-body asymptotic slope is $\alpha \equiv (3/5)\alpha_{\rm SI} = 0.4$), $\beta_{\rm SI} = 0.42$, $H_o = -2.6$, and $H_B = 8.1$. Integrating this size distribution gives a total CCKB mass $M_{\rm CC} \sim 3\times10^{-3}\,\Mearth$, in agreement with the independent estimate of $2\times10^{-3}\,\Mearth$, uncertain by a factor of $\sim 3$, by \citet{2023ApJ...947L...4P}, distributed across an annulus of area $2\pi a_0\,\Delta a$ with $a_0 = 44.5$~AU and $\Delta a = 5$~AU, so that
\begin{equation}
\Sigma \sim \frac{M_{\rm CC}}{2\pi a_0\,\Delta a} \sim 6\times10^{-5}~{\rm g~cm}^{-2}\,.
\end{equation}

We discretize this mass function into $14$ logarithmic bins spanning $D = 5$ to $300$~km; we verified that lowering the small-$D$ cutoff further changes the integrated stirring by less than $1\%$. We integrate Equations~(\ref{eq:osi_e})-(\ref{eq:osi_i}) for $4.5$~Gyr in each bin, using the full OSI02 bridging formulas for the rate coefficients. The dynamically cold initial condition $e = i = 10^{-4}$~rad is chosen well below the floor expected from formation (Section~\ref{sec:born}) and several orders of magnitude below the observed dispersions, so that the inferred final dispersions reflect the integrated stirring rather than the initial value. The inclination dispersion of the largest bodies reaches $i_{\rm rms} \sim 0.03^\circ$; if all of the CCKB mass is instead concentrated into the single largest size bin, which is the configuration that maximizes stirring, the outcome rises only to $i_{\rm rms} \sim 0.16^\circ$. Both are more than an order of magnitude below the observed $\sigma_i \simeq 1.7^\circ$, and Equation~(\ref{eq:scaling}) shows that closing the gap would require increasing $\Sigma\,\rho\,D^3$ by a factor of $(1.7/0.16)^4 \sim 10^4$. Self-stirring by the present CCKB size distribution cannot reach the observed level. The escape-velocity relation of \citet{2020AJ....159..101B} gives the saturation value self-stirring would reach only if the belt were stirred to Safronov number of order unity, not the level the available mass achieves in $4.5$~Gyr. We have used the present mass of the cold belt; even a belt $10^3$ times more massive, maintained for $4.5$~Gyr, would by Equation~(\ref{eq:scaling}) raise the maximal outcome only to $\sim 0.9^\circ$.

\section{Stirring by Other Populations}
\label{sec:hotstir}

The hot classical population carries a mass about $6-30$ times that of the cold belt \citep{2014ApJ...782..100F, 2023ApJ...947L...4P}, a substantial fraction of its orbits pass through the $42-47$~AU annulus, and its bodies cross the cold-belt midplane twice per orbit. It is therefore a natural candidate for external stirring of the CCKB, and we evaluate its contribution quantitatively here. We first compute the present-day OSI02 stirring rate due to the hot population, then close the section with a separate argument from the survival of the cold belt's widest binaries that bounds the time-integrated hot flux independently of the assumed size distribution.

The OSI02 formalism extends to this case if the hot population is treated as a background of perturbers whose local number density at the cold-belt midplane is reduced by a geometric factor equal to the fraction of orbital time that hot bodies spend inside the cold-belt disk. A hot body on an orbit of inclination $i_{\rm h}$ spends a fraction $\sim \sigma_{i,{\rm CC}}/\sigma_{i,{\rm h}}$ of its vertical oscillation inside a layer of half-thickness $\sim a_0\,\sigma_{i,{\rm CC}}$; with $\sigma_{i,{\rm CC}} \simeq 1.7^\circ$ and $\sigma_{i,{\rm h}} \sim 15^\circ$ \citep{2001AJ....121.2804B, 2011AJ....142..131P, 2017AJ....153..236P} this gives
\begin{equation}
\label{eq:foverlap}
f_{\rm overlap} \sim \frac{\sigma_{i,{\rm CC}}}{\sigma_{i,{\rm h}}} \sim 0.1\,.
\end{equation}
Equation~(\ref{eq:foverlap}) is accurate to a factor of order unity; the time-average of a harmonic vertical oscillation carries an additional factor $2/\pi$. We therefore replace $n_s(m)$ in Equations~(\ref{eq:osi_e})-(\ref{eq:osi_i}) with an effective hot-population surface number density $n_{s,{\rm h}}^{\rm eff}(m) = f_{\rm overlap}\,n_{s,{\rm h}}(m)$ and evaluate the rate coefficients for the cold-hot relative kinematics.
The relative speed at $a_0 = 45$~AU is
\begin{equation}
v_{\rm rel} \sim v_K\,\sqrt{e_{\rm h}^2 + i_{\rm h}^2} \sim 1.3~{\rm km~s}^{-1}
\end{equation}
for hot kinematics $(e_{\rm h}, i_{\rm h}) \sim (0.15, 15^\circ)$ \citep{2011AJ....142..131P}, many times the Hill-scale escape speed of any cold-belt body, so gravitational focusing is negligible and the encounters are dispersion-dominated.

For the hot-population size distribution we adopt the cold-belt shape of Equation~(\ref{eq:kavelaars}) with a normalization factor of $\sim 2.2$ larger (matching the relative normalization observed by \citet{2023ApJ...947L...4P} over $5.5 < \Heff < 8.3$), and augment it with an explicit dwarf-planet population of five bodies of $D \sim 2000$~km (Pluto, Eris, Makemake, Haumea, Gonggong) that extends the hot distribution beyond the cold-belt streaming-instability taper.
Converting to diameter with the hot-population albedo $p_r = 0.08$ \citep{2023ApJ...947L...4P}
 and bulk density $\rho = 1000~{\rm kg~m}^{-3}$ used in Section~\ref{sec:selfstir}, we integrate the OSI02 equations for $4.5$~Gyr starting from the dynamically cold initial condition $e = i = 10^{-4}$~rad and find
\begin{equation}
\label{eq:hotstir_result}
i_{\rm rms}^{\rm hot}(4.5~{\rm Gyr}) \sim 0.05^\circ\,,
\end{equation}
of the same order as the self-stirring estimate of Section~\ref{sec:selfstir} and a factor of $\sim 30$ below the observed value. The result is dominated by the $\sim 5$ dwarf-planet-class bodies of the hot population (Pluto, Eris, Makemake, Haumea, Gonggong), whose per-body $m^2$ exceeds that of the cold belt's largest $D \sim 300$~km bodies by a factor of nearly $10^5$ at the assumed uniform $\rho = 1000$~kg~m$^{-3}$, large enough to dominate the stirring integrand $\int n_s(m)\,m^2\,\dd m$. Removing the dwarf planets from the integration reduces $i_{\rm rms}^{\rm hot}$ to $\sim 0.006^\circ$, confirming their dominance. In reality Pluto, Makemake, and Haumea spend only about $20\%$ of their orbits at heliocentric distances of $42-47$~AU, and Eris and Gonggong about $5\%$, a radial factor that the uniform $f_{\rm overlap}$ omits, so Equation~(\ref{eq:hotstir_result}) is an upper bound on the present-day hot-population stirring. The uniform density $\rho = 1000$~kg~m$^{-3}$ still understates the masses of these dwarf planets, for which the measured densities are closer to $\rho \sim 2000$~kg~m$^{-3}$; adopting these values raises Equation~(\ref{eq:hotstir_result}) to $\sim 0.09^\circ$ but does not alter any of the conclusions below. The known $D \gtrsim 1000$~km inventory of the hot population is essentially complete from current wide-field surveys, so undiscovered objects in this size range cannot change the result. 
Because we represent the crossing hot population through the geometric overlap factor $f_{\rm overlap}$ rather than following individual high-inclination passages, and because the stirring is dominated by a handful of dwarf planets rather than a smooth background, this estimate is uncertain by a factor of a few; for the two densities above it gives $0.05-0.09^\circ$, $20-35$ times below the observed $\sigma_i$, so this uncertainty does not close the gap. The historical-flux argument below does not rely on it. Present-day hot-population stirring cannot excite the CCKB to the observed level of inclinations and eccentricities.

The hot population was more numerous and more massive in the past, so the present-day estimate is a lower bound on the historical hot-stirring of the cold belt. The relevant scaling differs from the self-stirring case. An external population with fixed velocity dispersion does not heat its own dispersion, so the rate $\dd i^2/\dd t$ is constant in time rather than self-quenching, and
\begin{equation}
\label{eq:hotscaling}
i_{\rm rms} \propto \left(\frac{f_{\rm overlap}\,\Sigma_{\rm h}\,\rho\,D^3\,t}{e_{\rm h}\,i_{\rm h}}\right)^{1/2}\,,
\end{equation}
a square-root rather than the quarter-power law of Equation~(\ref{eq:scaling}). The historical enhancement of the flux is nonetheless modest. \citet{2025NatAs...9...75C} computed the rate and speed of passages through the cold belt of the planetesimals scattered by Neptune in the migration simulation of \citet{2021ApJ...920L...9A}, relative to the rate at the end of the simulation, which corresponds to the present day. They find an encounter rate that exceeded the present one by more than $100\times$ during the first $\sim 35$~Myr and remained at least twice the present value for $\sim 1$~Gyr, with half of all encounters occurring in the first $\sim 100$~Myr. Integrated over the age of the solar system, this history exceeds the extrapolation of the present-day contribution to $4.5$~Gyr by only a factor of a few, and the encounter velocities they find, $\sim 1.5 - 3~{\rm km~s}^{-1}$, are higher than we adopted and so if anything weaken the stirring further. Even with this enhancement, hot-population stirring reaches at most $i_{\rm rms} \sim 0.1 - 0.2^\circ$, an order of magnitude below the observed value. Reaching $\sigma_i \simeq 1.7^\circ$ would require a time-integrated flux roughly $10^2$ times larger still, that is, a belt-crossing population far more massive than the one that implants the modern dynamic Kuiper belt in standard migration models ($\gtrsim 10^3\,\Mearth$ rather than the $10-20\,\Mearth$ of Section~\ref{sec:neptune_secular}).

The cold belt's ultra-wide binaries are consistent with this standard flux, since \citet{2025NatAs...9...75C} reproduce them with it, whether as primordial survivors or as tighter binaries widened by the same passages. A hot population massive enough to supply the required flux would have destroyed these binaries, and is therefore excluded. Neither the present nor the historical hot population can stir the CCKB to its observed velocity dispersions.

\section{Primordial Inclinations}
\label{sec:born}

If the CCKB was never dynamically excited, the observed $\sigma_i$ and $\sigma_e$ reflect the velocity dispersion set at formation. CCKBOs are thought to form by the in situ gravitational collapse of a settled particle layer through the streaming instability (SI) in a late, gas-poor protoplanetary disk (LC25), and the vertical shear instability (VSI) may additionally thicken that layer. A particle layer of vertical scale height $H_p$ subtends inclinations $i_{\rm rms} \sim H_p/a_0$; the in-plane eccentricity dispersion of a layer in balance with its turbulent driving is comparable to within a factor of order unity \citep{2007Icar..192..588Y}, so
\begin{equation}
\label{eq:ei_formation}
i_{\rm rms} \sim \frac{H_p}{a_0}\,,\qquad e_{\rm rms} \sim \frac{H_p}{a_0}\,.
\end{equation}
The inherited dispersions are therefore set by the layer thickness at collapse, and we evaluate $H_p/a_0$ first for the SI acting alone and then for the SI with additional VSI thickening.

LC25 showed that mm-sized particles at $40-50$~AU can collapse into CCKBOs via the SI during the final $2-5\%$ of the minimum-mass solar nebula (MMSN) gas lifetime. In their simulations the resulting particle layer has a vertical scale height $H_p \sim (0.01-0.02)\,H_g$, where $H_g$ is the gas scale height. Combining this with $H_g/a_0 \sim 0.065$ at $a_0 = 45$~AU (LC25) and Equation~(\ref{eq:ei_formation}) gives
\begin{equation}
\label{eq:si_irms}
i_{\rm rms} \sim e_{\rm rms} \sim (0.01\text{-}0.02)\,\frac{H_g}{a_0} \sim 0.04^\circ\text{-}0.07^\circ\,,
\end{equation}
more than an order of magnitude below the observed $\sigma_i \simeq 1.7^\circ$, and a factor of $\sim 50$ below the observed $\sigma_e \simeq 0.05$.

The VSI can in principle thicken the settled layer. \citet{2025A&A...694A..57S}, hereafter SJF25, present gas-rich disk simulations spanning $10-100$~AU (appropriate for the outer solar system's formation epoch) and find, for mm-to-cm grains, a dimensionless vertical diffusion coefficient $\delta_z \equiv D_z/(c_s H_g) \sim 10^{-3}$, where $D_z$ is the vertical diffusion coefficient, $c_s$ the gas sound speed, and $H_g = c_s/\Omega$ the gas scale height. They find, separately, that the VSI displaces the dust-layer centroid from the midplane by $A \sim 0.1\,H_g$, corresponding to an optimistic $i_{\rm rms} \sim A/a_0 \sim 0.4^\circ$. The conditions under which the CCKB forms, however, are gas-poor rather than gas-rich. In the gas-depleted late-disk regime of LC25 the Stokes number of the relevant particles is $\mathrm{St} \sim 0.4-1$, since $\mathrm{St} \propto 1/\Sigma_g$, rather than the $\mathrm{St} \ll 1$ of the gas-rich SJF25 simulations. The settling-diffusion relation \citep{2007Icar..192..588Y}
\begin{equation}
\label{eq:hp_settling}
\frac{H_p}{H_g} \sim \sqrt{\frac{\delta_z}{\mathrm{St}}}\,,
\end{equation}
evaluated at $\delta_z \lesssim 10^{-3}$ and the gas-poor $\mathrm{St} \sim 0.4-1$, gives $H_p/H_g \sim 0.03-0.05$ and the more realistic
\begin{equation}
\label{eq:vsi_irms}
i_{\rm rms} \sim e_{\rm rms} \sim (0.03\text{-}0.05)\,\frac{H_g}{a_0} \sim 0.1^\circ\text{-}0.2^\circ\,.
\end{equation}
Even the optimistic gas-rich bound, $i_{\rm rms} \lesssim 0.4^\circ$ and $e_{\rm rms} \lesssim 0.007$, lies far below the observed dispersions, $i_{\rm rms} = \sqrt{2}\,\sigma_i \simeq 2.4^\circ$ and $e_{\rm rms} = \sqrt{2}\,\sigma_e \simeq 0.07$ (shortfalls of $\simeq 6$ and $\simeq 10$), and the realistic gas-poor estimate is several times smaller still. High Stokes numbers make settling efficient relative to turbulent lofting, so the layer is thin regardless of the driving mechanism. We conclude that primordial formation cannot set the observed CCKB velocity dispersions.

\section{Neptune's Migration and the Giant-Planet Instability}
\label{sec:neptune}

Because Neptune is the nearest massive body and its migration history is the main source of dynamical sculpting across the trans-Neptunian region, it is the natural external perturber to consider for the CCKB. A Neptune-only history can couple to the cold belt through three channels: sweeping of secular resonances during Neptune's migration, steady secular forcing by Neptune on its post-migration orbit, or impulsive inclination kicks to Neptune during a late giant-planet instability followed by dynamical-friction damping by the residual planetesimal disk. The last two channels act primarily on the inclinations; Neptune's sweeping mean-motion resonances, which act instead on the eccentricities, are treated at the end of this section. We evaluate each in turn.

\subsection{Secular Resonance Sweeping}

The nodal secular resonance most relevant to the CCKB region is $\nu_{18}$, where a test particle's nodal precession rate matches $s_8$, the eigenfrequency of Neptune's node; the apsidal resonance $\nu_8$, which excites eccentricities, is the analogous resonance with $g_8$, the eigenfrequency of Neptune's perihelion. In the current solar system $\nu_{18}$ lies near $40-41$~AU and $\nu_8$ near $40-42$~AU, interior to the CCKB \citep{1991Icar...93..316K, 1995AJ....110.3073D, 2015AJ....150...68N}. Each location is set by the planetary configuration and tracks Neptune's 3:2 mean-motion resonance, staying $\sim 1-2$~AU beyond it. Because the 3:2 resonance reaches its present $39.4$~AU only at the end of Neptune's migration, both resonances remain below $42$~AU throughout and never sweep the CCKB annulus; the higher-order nodal resonances lie further interior still. Secular resonance sweeping during Neptune's migration therefore cannot excite the CCKB.

\subsection{Steady Secular Forcing}
\label{sec:neptune_secular}

The remaining two channels are both limited by timing. CCKB formation is thought to occur in the final $0.1-0.5$~Myr of the gas disk, when only $2-5\%$ of the MMSN gas remains (LC25). Giant-planet instabilities are invoked tens of Myr later \citep{2005Natur.435..459T, 2012AJ....144..117N}, long after the gas is gone, so any secular excitation of the newly formed belt must be purely gravitational and must compete with the precession induced by the residual planetesimal disk. Standard migration models place a $10-20\,\Mearth$ planetesimal disk at $20-30$~AU \citep{2005Natur.435..459T, 2012AJ....144..117N, 2015AJ....150...68N}, with an outer truncation near $30$~AU imposed to prevent Neptune from migrating too far. Such a disk detunes Neptune's and the CCKB's precession rates, making secular excitation of $42-47$~AU harder, not easier, as we show below.

The nodal precession rate of a body at $a_1$ due to a perturber of mass $m_2$ at $a_2$ is, to leading order in Laplace-Lagrange secular theory \citep{1999ssd..book.....M},
\begin{equation}
\label{eq:s_ext}
s_{12} = -\frac{n_1}{4}\,\frac{m_2}{\Msun}\,\alpha\,b_{3/2}^{(1)}(\alpha)\,,
\end{equation}
where $n_1 = \sqrt{G\Msun/a_1^3}$, $\alpha = \min(a_1,a_2)/\max(a_1,a_2)$, and $b_{3/2}^{(1)}$ is the usual Laplace coefficient. Summing the effects of the four giant planets at $a_{\rm CC} = 44.5$~AU gives a CCKB free nodal precession rate $B \approx -0.38$~arcsec~yr$^{-1}$, of which Neptune contributes $B_n \approx -0.25$~arcsec~yr$^{-1}$; with Neptune's eigenfrequency $s_8 \approx -0.69$~arcsec~yr$^{-1}$, the Neptune-CCKB detuning is $|s_8 - B| \approx 0.3$~arcsec~yr$^{-1}$ (a precession period of $\sim 4$~Myr). The corresponding forced inclination, $i_{\rm forced} = i_N\,|B_n|/|s_8 - B| \approx 1.4^\circ$ for Neptune's $i_N = 1.8^\circ$, is comparable to the observed $\sigma_i \simeq 1.7^\circ$.

The residual planetesimal disk lowers this forced inclination. Late in Neptune's migration the disk retains $10-20\,\Mearth$ between $20$ and $30$~AU, with Neptune just beyond its outer edge near $30$~AU. A disk of surface density $\Sigma(a)$ interior to Neptune contributes a nodal rate
\begin{equation}
\label{eq:s_disk}
s_{\rm disk}(a_1) = -\frac{n_1}{4\Msun}\int 2\pi a\,\Sigma(a)\,\alpha\,b_{3/2}^{(1)}(\alpha)\,\dd a\,,
\end{equation}
which for the fiducial disk gives $s_{\rm disk} \approx -4$~arcsec~yr$^{-1}$ at Neptune, several times its planetary eigenfrequency. The disk torques the cold belt as well, but because the belt lies well beyond the disk's $30$~AU outer edge this adds only $\sim -0.1$~arcsec~yr$^{-1}$ to the belt's rate, shifting it from $B \approx -0.38$ to $B' \equiv B + s_{\rm disk}(a_{\rm CC}) \approx -0.48$~arcsec~yr$^{-1}$. Neptune, sitting just outside the disk, is affected far more strongly, its nodal rate becoming $s_8 + s_{\rm disk} \approx -4.7$~arcsec~yr$^{-1}$. The relevant detuning is the difference between these two disk-modified rates, $|(s_8 + s_{\rm disk}) - B'|$, which grows from $|s_8 - B| \approx 0.3$~arcsec~yr$^{-1}$ without the disk to $\approx 4.2$~arcsec~yr$^{-1}$ with it. Since $i_{\rm forced} = i_N\,|B_n|/|(s_8 + s_{\rm disk}) - B'|$ and the coupling $B_n$ is set by masses and semimajor axes alone, unchanged by the distant disk, the forced inclination falls from $1.4^\circ$ to $\approx 0.1^\circ$.

The forced inclination is common to every member of the belt and is not the dispersion of free inclinations about the mean plane that $\sigma_i$ measures, so a cold-born belt acquires only the common forced inclination. It converts to free inclination when the forced plane shifts, as the disk disperses or Neptune's orbit evolves, and the spread in nodal precession rate across the belt then mixes the released phases into a genuine dispersion. The free inclination released this way cannot exceed the forced inclination, which the disk holds near $0.1^\circ$, and because the disk disperses over tens of Myr \citep{2018ARA&A..56..137N}, slower than the $\sim 4$~Myr precession period, the belt largely follows the shifting plane, so only a fraction of the forced inclination is frozen in as free inclination, at most a few tenths of a degree. Steady secular forcing therefore leaves a free-inclination dispersion several times below the observed level.

\subsection{Impulsive Kicks during the Instability}

If Neptune suffered one or more large impulsive inclination kicks during the giant-planet instability, each kick would partially propagate to the CCKB before being damped by dynamical friction with the residual planetesimal disk. To quantify this we follow the secular framework of \citet{2011ApJ...738...13B} and write the complex inclination variable $y_{\rm KBO} = i\,\exp(\mathrm{i}\Omega)$, where $i$ is the orbital inclination, $\Omega$ the longitude of node, and $\mathrm{i} = \sqrt{-1}$, satisfying
\begin{equation}
\label{eq:ykbo}
\frac{\dd y_{\rm KBO}}{\dd t} = \mathrm{i} B\,y_{\rm KBO} + \mathrm{i} B_n\,y_N\,,
\end{equation}
with $B$ the free nodal precession rate of the KBO from the four giant planets, without the residual disk (the disk-free rate defined above), $B_n$ the Neptune-KBO coupling, and $y_N = i_N^0\,\exp[(\mathrm{i} f - 1/\tau_i)t]$ describing Neptune's damped oscillation at rate $f$ with damping time $\tau_i$. Solving with $y_{\rm KBO}(0) = 0$ and letting $t \gg \tau_i$ gives the surviving free inclination of the KBO,
\begin{equation}
\label{eq:ifinal}
i_{\rm final} = \frac{i_N^0\,\tau_i\,B_n}{\sqrt{1 + \tau_i^2\,(f - B)^2}}\,,
\end{equation}
which has two limits. When damping is slow ($\tau_i|f-B| \gg 1$), it reduces to $i_{\rm final} \sim i_N^0\,B_n/|f-B|$, the inclination to which a KBO is secularly forced by Neptune in the absence of damping; when damping is fast ($\tau_i|f-B| \ll 1$), it reduces to $i_{\rm final} \sim i_N^0\,\tau_i B_n$, smaller because rapid damping leaves the secular coupling little time to transfer Neptune's inclination to the KBO. For the CCKB the coupling and the precession-rate mismatch are comparable, $B_n/|f-B| \sim 1$ with $|f-B|$ of order the present Neptune-CCKB detuning $\sim 0.3$~arcsec~yr$^{-1}$ computed above, and the damping time $\tau_i \sim 10-30$~Myr adopted by \citet{2015AJ....150...68N} places the system in the slow-damping limit, with a transfer efficiency of $\simeq 0.8$. A quadrature sum of $N$ independent kicks then reaches the observed $\sigma_i \simeq 1.7^\circ$ when
\begin{equation}
\label{eq:nkicks}
\sqrt{N}\,\delta i_N\,\frac{\tau_i\,B_n}{\sqrt{1 + \tau_i^2\,(f - B)^2}} \simeq 1.7^\circ\,,
\end{equation}
which, neglecting the disk's suppression of the transfer, is satisfied by $N \sim 3$ kicks of amplitude $\delta i_N \sim 1.2^\circ$, or a single $\delta i_N \sim 2^\circ$ kick. Such amplitudes are plausible in close encounters with a rogue ice giant \citep{2011ApJ...742L..22N, 2012AJ....144..117N}, so the observed dispersion level is in principle reachable if such kicks are invoked. Whether the resulting distribution matches the observed shape and radial structure is a separate question.

Three features of the resulting cold-belt velocity distribution argue against impulsive kicks as a complete solution. First, the observed free inclinations are smoothly distributed and well approximated by a Rayleigh distribution (Figure~\ref{fig:rayleigh}). A Rayleigh distribution in inclination magnitude is what one obtains from an isotropic 2D Gaussian in $(i\cos\Omega, i\sin\Omega)$, and by the central limit theorem such a Gaussian is the generic outcome of superposing many independent random kicks; a small number of kicks that each imprint a common phase on the whole belt does not reproduce it. A single large kick imprints the same phase on every test particle and produces a narrow, non-Rayleigh distribution of $i_{\rm final}$; a small number of kicks improves matters only marginally. Reproducing a Rayleigh distribution with $N \lesssim 10$ kicks requires phase randomization between kicks, either through intervening secular precession or through stochastic variation of the damping timescale. Second, this estimate ignores the residual $10-20\,\Mearth$ planetesimal disk at $20-30$~AU introduced above. With the disk still present during the instability, Neptune's node precesses much faster than the belt's, worsening their rate mismatch from $\sim 0.3$ to $\approx 4$~arcsec~yr$^{-1}$ (Section~\ref{sec:neptune_secular}); the larger the mismatch, the less of each Neptune kick reaches the belt, so the kicks required are larger still. Third, at fixed precession rates secular transfer produces an excitation that is essentially uniform across the $42-47$~AU annulus, in both the inclination problem of Equation~(\ref{eq:nkicks}) and the analogous eccentricity problem, since neither the secular coupling, the damping time, nor the precession-rate mismatch varies significantly over this narrow range. It therefore cannot reproduce the observed factor-of-$2.5$ outward rise of $\sigma_e$ from $42$ to $47$~AU without separately imposing a radial dependence on the kick amplitude or damping prescription.

\subsection{Sweeping Mean-Motion Resonances}

Sweeping mean-motion resonances, by contrast, act locally in semimajor axis and can therefore imprint radial structure. \citet{2014Icar..232...81M} showed that slow sweeping of the $4{:}7$ resonance, now at $43.7$~AU, at the tail end of Neptune's migration removes moderate-eccentricity orbits interior to $43.5$~AU, while the $5{:}9$, ending at $44.5$~AU, imposes a truncation at $e \approx 0.1$ just beyond. These channels reproduce the low $\sigma_e$ of our three innermost bins, but they do not produce the more distant observed profile: $\sigma_e$ continues to rise from $0.052$ at $44.5$~AU to $0.083$ at $46.5$~AU, a $7.5\sigma$ increase lying at and beyond the outermost depleted region. More fundamentally, this sweeping depletes rather than excites. The test particles of \citet{2014Icar..232...81M} begin uniformly distributed in eccentricity up to $e = 0.2$, with inclinations below $2^\circ$ by construction, and with the observed eccentricity
distribution then resulting from preferential removal of the
higher-eccentricity objects. So this scenario presupposes a belt-wide, eccentricity-only excitation with no identified source (Sections~\ref{sec:selfstir}-\ref{sec:neptune}). The $2{:}1$ resonance, which swept the entire belt before settling at $47.7$~AU, likewise excites eccentricities but changes inclinations little, and the survival of the belt's low eccentricities through its passage, and through Neptune's eccentric phase, is a standing constraint on Neptune's migration and eccentricity damping \citep{2012ApJ...746..171W, 2012ApJ...750...43D}. The resonances inside the belt today (the $5{:}3$, $7{:}4$, and $9{:}5$, the last two being the $4{:}7$ and $5{:}9$ above) change inclinations appreciably only for objects in or near them \citep{2005EM&P...97..107L, 2011ApJ...736...11V}, and our sample excludes resonant objects.

\subsection{Comparison with $N$-body Models}
\label{sec:neptune_nbody}

$N$-body models of Neptune's migration and the giant-planet instability show that such histories can reach the observed inclinations \citep{2003Icar..161..404G, 2015AJ....150...68N, 2016ApJ...825...94N, 2018Icar..306..319G, 2019AJ....157...67Q, 2020Icar..33913605D, 2021ApJ...908L..47N, 2021Icar..35514122C, 2021A&A...650A.161P, 2024Icar..41516057K, 2025Icar..44216733K, 2026MNRAS.547ag366L}. Two of these models follow an initially cold belt formed in place. In the grainy migration of \citet{2026MNRAS.547ag366L}, the cold classicals reach median inclinations of $1.8-2.2^\circ$ ($3.6^\circ$ when the Pluto-mass bodies are self-gravitating). After the violent five-planet instability of \citet{2018Icar..306..319G}, the distributions of $a$, $e$, and $i$ are consistent with those observed ($p > 0.05$ in one-dimensional Kolmogorov-Smirnov tests) in two of the $12$ runs that the authors selected by eye from $2000$ integrations, and in a third after the disk's outer edge was tuned to $44.5$~AU. The observed belt, however, is also structured in semimajor axis: $\sigma_e$ rises outward by a factor of $2.5$ while $\sigma_i$ stays flat (Figure~\ref{fig:obs_sigma}), and none of these models has been shown to reproduce this structure. One-dimensional tests of the $a$, $e$, and $i$ distributions are insensitive to how $e$ varies with $a$.

A small number of impulsive kicks reaches the level but reproduces neither the Rayleigh shape nor the radial gradient; a stochastic history of many kicks recovers the shape but is not expected to produce the gradient, since secular transfer at fixed precession rates, like stirring by any radially-broad reservoir, is nearly uniform across the narrow annulus; and resonance sweeping depletes or truncates eccentricities locally but supplies no belt-wide excitation and little inclination \citep{2015AJ....150...68N}. Combinations of these processes have not been shown to produce the joint profiles either. This missing structure is a key motivator of the additional-planet simulations of Section~\ref{sec:nbody}. Even were a Neptune-only history the more plausible option, the effects of a temporarily-present external planet would merit examination in their own right.

Table~\ref{tab:mechanisms} summarizes Sections~\ref{sec:selfstir}-\ref{sec:neptune}.

\begin{deluxetable}{lcc}
\tablewidth{\columnwidth}
\tabletypesize{\small}
\tablecaption{Inclination dispersion predicted by each mechanism, compared with the observed $\sigma_i \simeq 1.7^\circ$ ($i_{\rm rms} \simeq 2.4^\circ$), and whether the mechanism has been shown to produce the outward rise of $\sigma_e$.\label{tab:mechanisms}}
\tablehead{\colhead{Mechanism} & \colhead{$i_{\rm rms}$} & \colhead{Rise of $\sigma_e$}}
\startdata
Self-stirring (Sec.~\ref{sec:selfstir}) & $0.03-0.16^\circ$ & no \\
Hot classicals (Sec.~\ref{sec:hotstir}) & $0.05-0.2^\circ$ & no \\
Formation (Sec.~\ref{sec:born}) & $0.04-0.4^\circ$ & no \\
Neptune, secular (Sec.~\ref{sec:neptune}) & $\lesssim 0.3^\circ$ & no \\
Neptune, kicks (Sec.~\ref{sec:neptune}) & observed level & no \\
Neptune, $N$-body (Sec.~\ref{sec:neptune_nbody}) & observed level & no \\
Additional planet (Sec.~\ref{sec:nbody}) & observed level & yes \\
\enddata
\end{deluxetable}

\section{$N$-body Simulations}
\label{sec:nbody}

Sections~\ref{sec:selfstir}-\ref{sec:neptune} disfavor every internal and Neptune-only mechanism as a complete explanation of the observed level and radial shape of the CCKB's free-inclination and free-eccentricity distributions. Nor has any combination of these mechanisms been shown to reproduce the observed signature (Section~\ref{sec:neptune_nbody}). One yet-unexplored possibility is a single additional body, a planet present in or near the trans-Neptunian region for a limited time, which heats the belt by close encounters before being removed from its stirring orbit (Section~\ref{sec:discussion}). This class of perturber has been invoked independently for several other outer-solar-system structures (see Section~\ref{sec:discussion}). Rather than asking which single body is the best fit, we identify the range of planet parameters that reproduces the observed excitation. 

\subsection{Setup}
\label{sec:nbody_setup}

All $n$-body simulations in this paper use the \texttt{REBOUND} package \citep{2012A&A...537A.128R} with the \texttt{MERCURIUS} hybrid symplectic integrator \citep{2019MNRAS.485.5490R}, a base time step $\Delta t = 0.5$~yr, and a Hill-radius switching factor of $3$. Each integration contains the Sun, the four giant planets, one additional massive planet of mass $m_p$, semimajor axis $a_p$, perihelion $q_p$, and inclination $i_p$, and $N_{\rm tp} = 800$ massless test particles. The giant planets are placed on their present-day semimajor axes but with eccentricity and inclination set to zero, an idealization that removes the need for a forced-to-free element conversion and isolates the excitation imparted by the additional planet from that of Neptune migration or a giant-planet instability, neither of which has been shown to reproduce the observed radial structure on its own (Section~\ref{sec:neptune}). The additional planet and mutual perturbations give the giant planets only small eccentricities and inclinations: for the six best-fitting planets of Table~\ref{tab:top10}, up to their best-fit times, Neptune's eccentricity stays below $0.012$ (its present value is $0.009$) and the giants' inclinations stay below $0.6^\circ$. These eccentricities have little effect on the belt: in the $4.5$~Gyr integration of Section~\ref{sec:discussion} with a $0.05\,\Mearth$ planet at $(a_p, q_p, i_p) = (55~{\rm AU}, 50~{\rm AU}, 2^\circ)$, in which the giant planets reach comparable eccentricities, the belt reaches only $\sigma_e \simeq 0.004$ and $\sigma_i \lesssim 0.1^\circ$ in every bin. The classical region is sensitive to the configuration of Uranus and Neptune, in particular to their proximity to their mutual $2{:}1$ resonance \citep{2007MNRAS.378.1153C, 2012ApJ...750...43D, 2024PSJ.....5..135G, 2024Icar..41516057K}. This integration, which holds Uranus and Neptune on their present semimajor axes, shows that their present configuration does not by itself excite the belt. Holding the giants on their final orbits is also consistent with the timescales involved, since most of Neptune's migration and any early instability occur within a few tens of Myr in standard histories \citep{2015AJ....150...68N, 2018ARA&A..56..137N}, shorter than or comparable to the favored residence times found below, although a slow tail of migration may continue for several hundred Myr \citep{2016AJ....152..133K, 2018Icar..306..319G}. In the models of \citet{2026MNRAS.547ag366L}, Neptune's migration follows a fast phase with a median $e$-folding time of $4$~Myr and then a slower one with a median of $55$~Myr \citep[consistent with][]{2024Icar..41516057K}, so Neptune may still have been migrating slowly during the planet's residence; this slow phase acts on the belt mainly through the sweeping of mean-motion resonances (Section~\ref{sec:neptune}). The test particles are drawn uniformly in semimajor axis over $a \in [42, 47]$~AU with $e = i = 0$ at $t = 0$ and random mean anomaly; because the giant planets are on circular, coplanar orbits the simulation contains no secular forced component, so the simulated $\sigma_e(a)$ and $\sigma_i(a)$ are free-element dispersions directly comparable to the observed free elements, with no forced component to subtract. Particles are removed if they become unbound (orbital energy $E > 0$), reach a heliocentric distance $r > 500$~AU, physically collide with a planet, or fall inside $0.5$~AU from the Sun. Each realization is integrated for $100$~Myr with snapshots every $1$~Myr, yielding $101$ snapshots over which the belt's evolving $\sigma_e(a)$ and $\sigma_i(a)$ profiles are scored against observations.

\subsection{Parameter Grid}
\label{sec:nbody_grid}

We explore a five-dimensional grid of $2100$ integrations. The ten planet masses are \\ $m_p \in \{0.5, 1.0, 1.5, 2.0, 2.5, 3.0, 3.5, 4.0, 4.5, 5.0\}\,\Mearth$, spanning the sub-Earth through super-Earth range for which an additional outer body has been discussed in the solar-system literature (see Section~\ref{sec:discussion}). The seven semimajor axes $a_p \in \{50, 55, 60, 65, 80, 100, 150\}$~AU cover the region just outside the cold belt out to the scale of the detached disk (non-resonant objects beyond Neptune's $2{:}1$ resonance with $e > 0.24$ that do not interact strongly with Neptune; \citealp{2008ssbn.book...43G}). The three perihelia $q_p \in \{40, 42, 50\}$~AU sample three configurations with respect to the cold belt: $q_p = 40$~AU places the planet's perihelion well inside the belt's inner edge, $q_p = 42$~AU places it at the inner edge, and $q_p = 50$~AU places it outside the outer edge so that the planet never enters the belt. The five inclinations $i_p \in \{2^\circ, 5^\circ, 10^\circ, 20^\circ, 40^\circ\}$ span from nearly coplanar through the prograde-high-$i$ regime characteristic of scattering objects, whose close encounters with Neptune change their semimajor axes by more than $1.5$~AU within $10$~Myr \citep{2008ssbn.book...43G}. We run two random-seed realizations per planet; each seed redraws the test particles' semimajor axes and mean anomalies, the orbital phases of the giant planets, and the planet's argument of perihelion, longitude of node, and true anomaly, the angles drawn uniformly in the range $0-2\pi$. A planet is defined by the quadruple $(m_p, a_p, q_p, i_p)$, so the grid contains $1050$ distinct planets and $2100$ independent integrations totaling $2.1\times10^5$~Myr of integrated simulation time.

\subsection{Observational Target}
\label{sec:nbody_obs}

We compare each run against the $N = 741$-object CCKB sample described in Section~\ref{sec:intro}, with the free elements of SCT25. We bin the 
objects in five $1$-AU bins centered on $a \in \{42.5, 43.5, 44.5, 45.5, 46.5\}$~AU, populated by $125$, $275$, $221$, $82$, and $38$ objects, respectively. In each bin we fit a Rayleigh distribution to the free eccentricities and free inclinations independently by maximum likelihood, and propagate uncertainties on the fitted $\sigma$ values by bootstrap resampling of the bin contents $10^3$ times. The resulting profiles are 
\begin{align}
\label{eq:sigma_e_obs}
\sigma_e^{\rm obs}(a) &= \{0.033, 0.041, 0.052, 0.070, 0.083\}\,,\\
\label{eq:sigma_i_obs}
\sigma_i^{\rm obs}(a) &= \{1.57^\circ, 1.46^\circ, 1.48^\circ, 1.52^\circ, 1.69^\circ\}\,,
\end{align}
with $1\sigma$ bootstrap uncertainties
\begin{align}
\label{eq:sigma_e_err}
\delta\sigma_e^{\rm obs}(a) &= \{0.0018, 0.0013, 0.0011, 0.0028, 0.0040\}\,,\\
\label{eq:sigma_i_err}
\delta\sigma_i^{\rm obs}(a) &= \{0.060^\circ, 0.042^\circ, 0.042^\circ, 0.078^\circ, 0.108^\circ\}\,,
\end{align}
For a Rayleigh distribution the expected fractional uncertainty in $\sigma$ is $1/(2\sqrt{N_{\rm bin}})$, or $3-8\%$ for these bins, a factor of $\sqrt{2}$ below the $\sigma/\sqrt{2N}$ convention that we adopt for the simulated profiles (see the footnote accompanying Equation~\ref{eq:chi2}). The bootstrap uncertainties are comparable to or smaller than the Rayleigh value; they are smaller where the squared elements are less spread out than for a Rayleigh distribution, as for the inclinations, which are cut off at $4^\circ$.

The radial trend in $\sigma_e$ is not an artifact of the sample, which could in principle be shaped by the survey flux limit or by the dynamical classification. At fixed semimajor axis, higher eccentricity brightens an object near perihelion but places it near aphelion for most of the orbit, so a flux-limited survey weights an orbit by the time average of the number of detectable objects along it; for a magnitude distribution locally of the form $N(<H) \propto 10^{\alpha H}$, this weight is the time average of $(r/a)^{-10\alpha}$, equal to $(1+e^2/2)(1-e^2)^{-5/2} \approx 1 + 3e^2$ for $\alpha = 0.4$. Across the local slopes of the Equation~(\ref{eq:kavelaars}) distribution at the magnitudes of the sample, $\alpha \approx 0.4-0.75$, the weight at the observed eccentricities is enhanced by $2-10\%$ in the outer belt and $\sim 1\%$ in the inner belt, and the resulting distortion of the fitted $\sigma_e$ is smaller still, far short of the observed factor-of-$2.5$ rise. The power-law average is valid here because a cold-belt orbit changes the limiting absolute magnitude by less than a magnitude between perihelion and aphelion, so the number of detectable objects varies by a factor of a few along the orbit; our argument would fail for a distant population visible only near perihelion. The dynamical classification of the sample, in turn, could imprint a trend only if its cuts truncated the cold population, and they do not: the only cut that acts on eccentricity, the exclusion of scattering orbits near the stability limit at $q \simeq 37$~AU, lies several AU below the lowest perihelia the cold population reaches \citep{2021ARA&A..59..203G}. An independent analysis shows the same rise: in the cold-population model of \citet{2011AJ....142..131P}, which was tested against survey detections with a survey simulator, eccentricities increase outward. Because the biases estimated above are small, we do not pass our simulated belts through a survey simulator. The morphological features that any successful mechanism must reproduce are the steep, nearly linear outward rise of $\sigma_e$ with $a$ (a factor of $\simeq 2.5$ across $4$~AU) and the essentially flat $\sigma_i$ profile. The ratio $\sigma_e/\sigma_i$ (both in radians) grows from $\simeq 1.2$ at $42.5$~AU to $\simeq 2.8$ at $46.5$~AU, requiring a mechanism that imprints a preferentially radial velocity component that strengthens with semimajor axis.

\subsection{Ranking Statistic}
\label{sec:nbody_stat}

For each snapshot of each integration we pool the surviving test particles of the two seed realizations of each planet into a single set, bin that set in the same five $1$-AU bins used for the observational target, compute maximum-likelihood Rayleigh parameters $\sigma_e^{\rm sim}(a)$ and $\sigma_i^{\rm sim}(a)$ in each bin, and form the reduced chi-squared $\chi^2_\nu$, chi-squared per degree of freedom,
\begin{align}
\label{eq:chi2}
\chi^2_\nu =\ & \frac{1}{N_{\rm dof}}\sum_{k=1}^{5}\frac{[\sigma_e^{\rm sim}(a_k) - \sigma_e^{\rm obs}(a_k)]^2}{[\delta\sigma_e^{\rm obs}(a_k)]^2 + [\delta\sigma_e^{\rm sim}(a_k)]^2} \nonumber\\
&+ \frac{1}{N_{\rm dof}}\sum_{k=1}^{5}\frac{[\sigma_i^{\rm sim}(a_k) - \sigma_i^{\rm obs}(a_k)]^2}{[\delta\sigma_i^{\rm obs}(a_k)]^2 + [\delta\sigma_i^{\rm sim}(a_k)]^2}\,,
\end{align}
with $N_{\rm dof} = 10$ (five eccentricity bins plus five inclination bins, with no model parameters fit within a given snapshot). The observational uncertainties are those of Equations~(\ref{eq:sigma_e_err})-(\ref{eq:sigma_i_err}); the simulation uncertainties are the Rayleigh maximum-likelihood standard errors $\delta\sigma^{\rm sim}(a_k) = \sigma^{\rm sim}(a_k)/\sqrt{2 N_k^{\rm sim}}$, where $N_k^{\rm sim}$ is the number of pooled simulated particles in bin $k$.\footnote{The factors of $2$ arise as follows. A width is a second moment: for a Gaussian of width $\sigma$ estimated from $M$ samples, the sampling variance of $\hat\sigma^2$ is $2\sigma^4/M$, so $\delta(\hat\sigma^2) = \sigma^2\sqrt{2/M}$, and since $\delta(\hat\sigma^2) = 2\sigma\,\delta\hat\sigma$, this gives $\delta\hat\sigma = \sigma/\sqrt{2M}$, not $\sigma/\sqrt{M}$. A Rayleigh sample carries two Gaussian components, $x = (g_1^2 + g_2^2)^{1/2}$, so $N$ Rayleigh samples constrain $\sigma$ as well as $M = 2N$ Gaussian samples would, and the strict maximum-likelihood error is $\sigma/\sqrt{4N} = \sigma/(2\sqrt{N})$. We adopt the wider form $\sigma/\sqrt{2N}$, the convention of observational TNO inclination fitting (e.g.\ \citealp{2009AJ....137.4917K, 2010AJ....140..350G}), applied to the simulated profiles; adopting the strict form would raise all reported $\chi^2_\nu$ by $\sim 30\%$ without affecting any ranking.} For a correct model, $\avg{\chi^2_\nu} = 1$ with standard deviation $\sqrt{2/N_{\rm dof}} \sim 0.45$ at $N_{\rm dof} = 10$. We use $\chi^2_\nu$ as a ranking statistic rather than a formal goodness-of-fit test. Our simulations impose idealized initial conditions (giant planets on circular orbits, no residual disk, no migration history), so we neither expect nor require formally acceptable fits. A planet that reproduces the observed profiles within the observational error bars on average yields $\chi^2_\nu \sim 1$; one with typical residuals of $\sim 2\sigma$ per bin yields $\chi^2_\nu \sim 4$ (since each of the ten bins then contributes $\sim 4$ to the unnormalized sum); and one clearly wrong in shape or level yields $\chi^2_\nu \gtrsim 10$. We regard the regime $\chi^2_\nu \lesssim 5$ as qualitatively successful, and the values reported below should be interpreted against this scale. The minimum we report is furthermore selected over $1050$ planets and $101$ snapshots, so even the best value is biased low by the search and does not constitute a formally acceptable fit.

Pooling lowers the per-bin Poisson noise by $\sqrt{2}$ but adds no free parameters, so $N_{\rm dof} = 10$ is unchanged and the interpretation of $\chi^2_\nu$ in the previous paragraph applies directly to the pooled statistic; we use the pooled $\chi^2_\nu$ as each planet's figure of merit. At each snapshot we apply three quality cuts: all five radial bins must be populated, each bin must contain at least $20$ surviving particles (of the $\simeq 320$ pooled particles each bin initially contains), and at least $20\%$ of the initial belt must remain bound. In practice these cuts never rescue a poor planet, because heavy particle loss and a poor fit are correlated. Every planet that reaches $\chi^2_\nu < 5$ passes all three cuts at every snapshot and still keeps more than three-quarters of its belt at its best-fit time, while the massive or belt-crossing ($q_p \leq 42$~AU) planets that eject most of their particles never fit well, bottoming out at $\chi^2_\nu \sim 40$. No planet owes a competitive score to an occasional fortuitous snapshot.
Each planet is then assigned its minimum pooled $\chi^2_\nu$ across the snapshots that pass all three cuts; the statistic is evaluated at every $1$~Myr snapshot from $t = 0$ to $100$~Myr, not only at the final one. The time of the best-fit snapshot is interpreted as the time at which the additional planet leaves its assumed orbit.

Although the fit uses only the Rayleigh widths, we have verified that the simulated distributions are themselves well approximated by Rayleigh distributions in each radial bin, apart from a modest excess of low inclinations for the nearly coplanar planets and, in the outermost bin, the absence of eccentricities above the planet-crossing limit.

\subsection{Results}
\label{sec:nbody_results}

\begin{figure}
\centering
\includegraphics[width=\columnwidth]{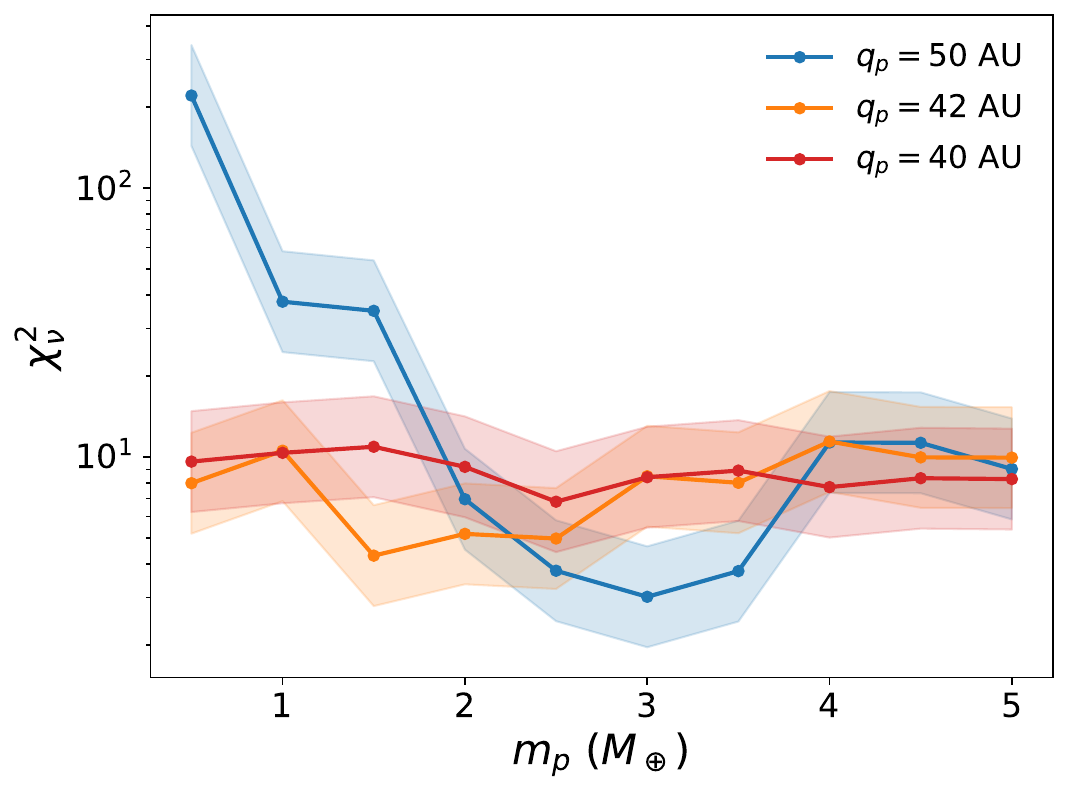}
\caption{Best pooled $\chi^2_\nu$ as a function of $m_p$, one curve per perihelion class ($q_p = 40$, $42$, and $50$~AU); each curve takes the lowest $\chi^2_\nu$ over the $(a_p, i_p)$ grid and over time at that $(m_p, q_p)$. Shaded bands show the $\pm 1\sigma$ seed-sampling uncertainty (Section~\ref{sec:nbody_seed}). The $q_p = 50$~AU class reaches $\chi^2_\nu \sim 3$ at $m_p = 2-4\,\Mearth$ and is the best fitting; the $q_p = 42$~AU class is competitive only through a narrow high-inclination pocket; the $q_p = 40$~AU class is not competitive at any mass.}
\label{fig:chi2_mass}
\end{figure}

A substantial region of parameter space reproduces the observed profile. 
At $q_p = 50$~AU, the configuration $a_p = 55$~AU, $m_p \in [2, 4]\,\Mearth$, $i_p = 2^\circ-5^\circ$ reaches $\chi^2_\nu \sim 3$ at $t \sim 50-70$~Myr. The lowest pooled $\chi^2_\nu$ in this region, and in the full grid, is obtained at $(m_p, a_p, q_p, i_p) = (3\,\Mearth, 55~{\rm AU}, 50~{\rm AU}, 2^\circ)$ at $t = 59$~Myr, with $\chi^2_\nu = 3.02$.\footnote{Note that this single configuration is not statistically distinguished from its neighbors: as Sections~\ref{sec:nbody_seed}-\ref{sec:nbody_robust} show, seed noise alone reshuffles the individual ranking and only the preference among perihelion classes is significant. We therefore treat this planet as representative of the favored $q_p = 50$~AU region rather than as a unique best fit.} A second competitive pocket lies at $q_p = 42$~AU, $i_p = 20^\circ$, $m_p \sim 1-3\,\Mearth$, and $a_p \sim 65$~AU, reaching $\chi^2_\nu \sim 4.3-5.2$ at $t \sim 10-30$~Myr. At $q_p = 40$~AU the best planet reaches only $\chi^2_\nu = 6.8$, which we regard as not competitive. A planet reproduces the observed profile over a broad range of mass, $m_p \sim 1-4\,\Mearth$, and semimajor axis, $a_p \sim 50-70$~AU, with inclination $i_p \lesssim 30^\circ$. The perihelion is more sharply constrained. Of the three values we sampled, only $q_p \approx 42$~AU, at the belt's inner edge, and $q_p \approx 50$~AU, just beyond its outer edge, are competitive; the $q_p = 50$~AU configurations give the best fits, by a factor of $\sim 2-3$ in $\chi^2_\nu$ over $q_p = 42$~AU at $m_p = 3-3.5\,\Mearth$, although $q_p = 42$~AU fits better at $m_p \le 2\,\Mearth$, while $q_p = 40$~AU fails at every mass. We trace these differences to the planet's location relative to the belt in Section~\ref{sec:nbody_robust}. Figure~\ref{fig:chi2_mass} shows the best $\chi^2_\nu$ as a function of $m_p$ at each $q_p$. The $q_p = 50$~AU curve is near-U-shaped, with low-mass planets failing to stir the belt to the observed level within $100$~Myr, high-mass planets over-exciting the outer belt before the inner belt catches up, and an intermediate mass minimizing the residual; the $q_p = 42$~AU curve shows a similar but less pronounced minimum at lower masses. 

Restricted to the five inclination bins alone, the fit selects little: $71$ of the $1050$ planets reach $\chi^2_\nu < 1$ at some epoch, spanning the full sampled ranges of mass, semimajor axis, perihelion, and inclination, because a nearly flat $\sigma_i$ profile at the observed level arises transiently in a wide range of configurations. Thus the inclination profile establishes that a perturber is required; the eccentricity profile determines which perturber.

\subsection{Seed-Sampling Uncertainty}
\label{sec:nbody_seed}

Two random seeds per planet capture only a fraction of the intrinsic variability in $\chi^2_\nu$ that comes from the discreteness of the $800$-particle simulated belt. To calibrate this, we re-ran the best-fit planet $(3\,\Mearth, 55~{\rm AU}, 50~{\rm AU}, 2^\circ)$ with $32$ independent seeds at $t = 59$~Myr and formed all $\binom{32}{2} = 496$ pairs of seed realizations, pooled as above. We fit the resulting $\chi^2_{\nu,{\rm pool}}$ distribution with a lognormal by maximum likelihood, with $\ln\chi^2_{\nu,{\rm pool}}$ approximately normally distributed with mean $\mu_{\ln\chi}$ and variance $\sigma_{\ln\chi}^2$, and find $\mu_{\ln\chi} = 1.55$ and $\sigma_{\ln\chi} = 0.43$. Because each seed redraws the planet's angular elements along with the belt phases, this width includes their contribution; a targeted search over the angular elements would be warranted only when fitting a specific planet, which is beyond the scope of this work. The width corresponds to a multiplicative $1\sigma$ uncertainty factor $f_\sigma \equiv \exp(\sigma_{\ln\chi}) = e^{0.43} \approx 1.54$, so a reported pooled $\chi^2_\nu$ carries a $1\sigma$ band $[\chi^2_\nu/1.54,\ 1.54\,\chi^2_\nu]$. The lognormal describes the $496$ pooled values well, reflecting that seed-to-seed fluctuations act multiplicatively on $\chi^2_\nu$, through correlated shifts in the simulated $\sigma$ profile, rather than as additive Gaussian noise.

The location parameter $\mu_{\ln\chi}$ is the median pooled $\chi^2_\nu$ of the calibration ensemble, $\exp(\mu_{\ln\chi}) \approx 4.7$. The main-grid value $\chi^2_\nu = 3.02$ at the same planet and snapshot sits about $1\sigma$ below this median, which is a favorable but unremarkable draw. The rank ordering of the $1050$ qualifying planets depends only on differences between their measured pooled $\chi^2_\nu$ values and on the multiplicative width applied to each of them, so any planet-specific offset between its single reported realization and its own (unmeasured) median cancels in the comparison provided every measured value is treated as one draw from its own lognormal. Only the width $\sigma_{\ln\chi}$ is needed, and we adopt the multiplicative noise factor $f_\sigma \approx 1.54$ above as the single noise prescription throughout. Calibrating at the best-fit planet is conservative, because the fractional change in $\chi^2_\nu$ induced by a given seed-to-seed fluctuation is largest where $\chi^2_\nu$ is smallest, so seed noise has the largest effect on rank order at the top of the list. Planets with $\chi^2_\nu \gg 1$ are clearly disfavored regardless of seed noise and do not affect the top ranking.

\subsection{Ranking Robustness}
\label{sec:nbody_robust}

A multiplicative factor of $\sim 1.5$ straddles several adjacent planets, so we propagate the lognormal seed noise $f_\sigma \approx 1.54$ through a Monte Carlo ensemble: for each of $5 \times 10^4$ draws, every one of the $1050$ qualifying planets has its measured $\chi^2_{\nu,{\rm pool}}$ multiplied by an independent lognormal random variate with $\sigma_{\ln\chi} = 0.43$, and the planet with the smallest perturbed value is recorded as the winner. The single most likely winner, $(3\,\Mearth, 55~{\rm AU}, 50~{\rm AU}, 2^\circ)$, wins $\sim 33\%$ of draws, and no other individual planet exceeds $17\%$. Grouping by perihelion, $q_p = 50$~AU planets collectively win $\sim 67\%$ of draws, $q_p = 42$~AU planets $\sim 25\%$, and $q_p = 40$~AU planets only $\sim 8\%$. The ordering by $q_p$ therefore survives the seed noise, even though the ordering within a single $q_p$ class does not.

The preference for $q_p = 50$~AU has a simple geometric origin. With its perihelion just beyond the outer edge, the planet stirs the belt through repeated external close passages without entering it, and stirs the outer edge most strongly because that is where the encounters are closest, producing a $\sigma_e$ profile that rises outward. A particle's eccentricity cannot exceed the ejection ceiling $q_p/a - 1$, which falls outward from $0.176$ at the inner edge to $0.075$ at $a = 46.5$~AU; beyond this the orbit becomes planet-crossing and the particle is removed. The observed $\sigma_e$ runs from $0.033$ to $0.083$ across the belt, so the outer bin sits at its ceiling while the inner bin lies well below its much higher one, pinning the outward profile near the observed amplitude.\footnote{Our choice of $q_p = 50$~AU is not particularly special; any orbit with perihelion just outside the CCKB would set a comparable ceiling at the outer bin.} For $q_p = 42$ and $40$~AU the planet's orbit crosses the belt and no ceiling shapes the profile, and both fit worse. Among them, $q_p = 42$~AU reaches a competitive fit in a narrow pocket of tilted orbits ($i_p \approx 20^\circ$, lifting the planet's belt crossings onto a pair of nodal radii), whereas $q_p = 40$~AU bottoms out at $\chi^2_\nu = 6.82$ at any sampled inclination.

\begin{figure}
\centering
\includegraphics[width=\columnwidth]{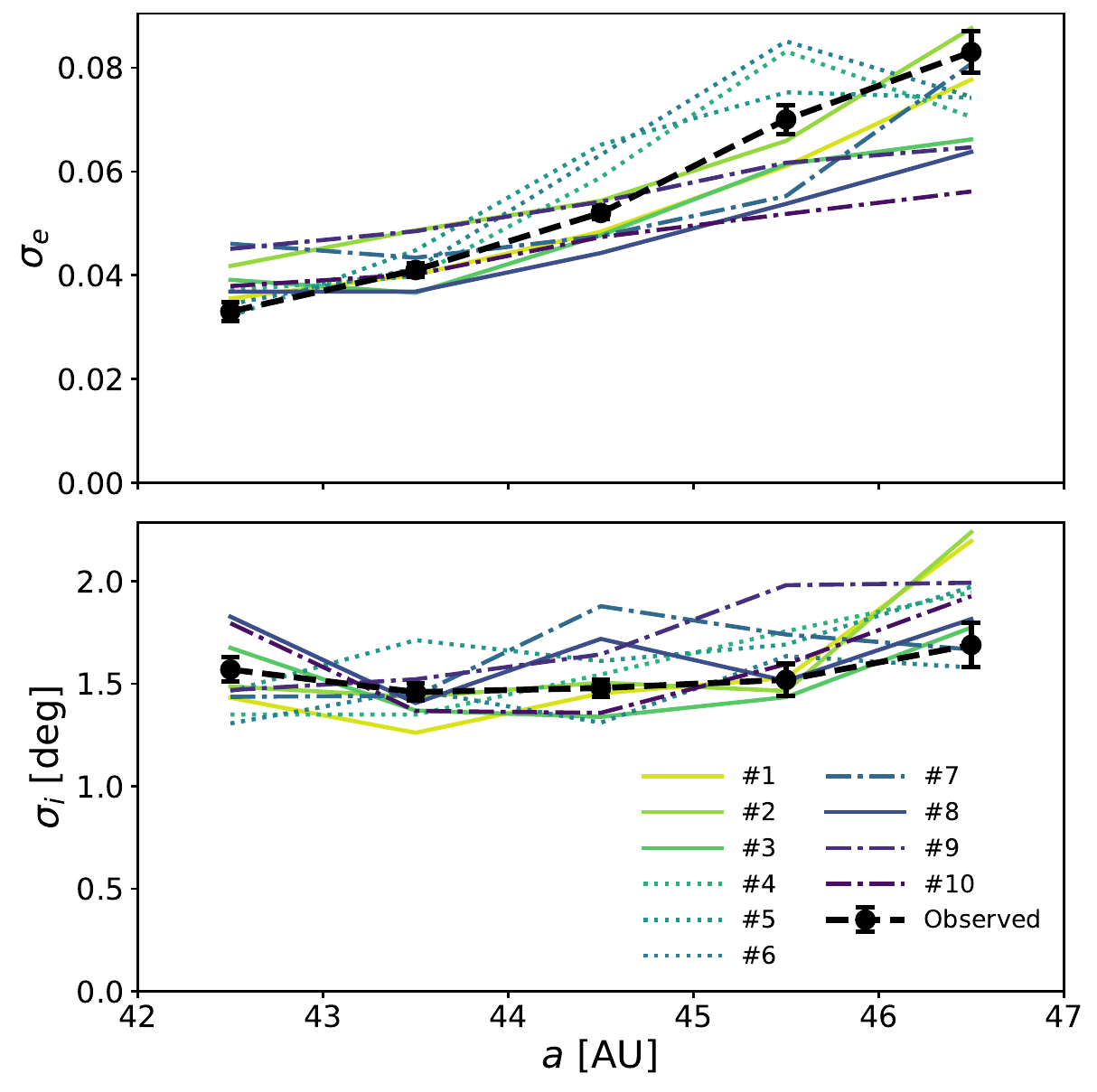}
\caption{Free-eccentricity profile $\sigma_e(a)$ (top) and free-inclination profile $\sigma_i(a)$ (bottom) of the top $10$ distinct planets (colored, ranked as in Table~\ref{tab:top10}), compared with the observed CCKB profiles (black, with bootstrap error bars). Line styles distinguish the $q_p = 50$~AU, $a_p = 55$~AU family (solid), the $q_p = 42$~AU, $a_p = 65$~AU, $i_p = 20^\circ$ family (dotted), and the remaining planets (dash-dotted). The parameters, best-fit time, $\chi^2_\nu$, and winning probability of each planet are given in Table~\ref{tab:top10}.}
\label{fig:top10}
\end{figure}

Figure~\ref{fig:top10} and Table~\ref{tab:top10} resolve the top of the ranking into two pockets. Ranks $1-3$ and rank $8$ are drawn from the $q_p = 50$~AU, $a_p = 55$~AU, $i_p = 2^\circ$ pocket at $m_p = 2-3.5\,\Mearth$, with combined $P({\rm win}) \sim 66\%$; ranks $4-6$ form the $q_p = 42$~AU, $a_p = 65$~AU, $i_p = 20^\circ$ high-inclination pocket at $m_p = 1-3\,\Mearth$, with combined $P({\rm win}) \sim 20\%$. Together the two pockets account for $\sim 87\%$ of winning draws; the remaining isolated entries (ranks $7$, $9$, $10$) are not a third pocket.

The two pockets differ in preferred mass and best-fit time. The $q_p = 50$~AU pocket prefers $m_p \sim 2-4\,\Mearth$ at $t \sim 50-70$~Myr; the $q_p = 42$~AU pocket prefers $m_p \sim 1-3\,\Mearth$ at $t \sim 10-30$~Myr, consistent with its closer perihelion driving faster excitation. Both peak times lie within the $\sim 100$~Myr residence time that \citet{2022ApJ...938L..23H} adopt for a $2\,\Mearth$ rogue planet.

The encounter timescale scales with semimajor axis as $\propto a_p^{3/2}$, so larger-$a_p$ planets deliver fewer perihelion passes per Myr. The preferred range $a_p \sim 55-65$~AU has orbital period $P_p \sim 400-500$~yr, so perihelion passages are frequent. Fit quality degrades at $a_p \geq 80$~AU within the $100$~Myr integration. This degradation could reflect insufficient integrated stirring rather than an unfavorable geometry. In Section~\ref{sec:nbody_longa} we extend the integration time of the $q_p = 50$~AU, $i_p = 2^\circ$, $m_p = 3\,\Mearth$ configuration to $1$~Gyr at $a_p \in \{55, 60, 65, 80, 100, 150\}$~AU to test whether the larger-$a_p$ planets reach competitive $\chi^2_\nu$ given enough time.

The preferred inclination also differs between the two competitive perihelia. The $q_p = 50$~AU pocket prefers nearly coplanar orbits ($i_p = 2-5^\circ$) that keep the planet close to the belt midplane and maximize the encounter rate at the outer edge. The $q_p = 42$~AU pocket instead prefers the tilted orbits discussed above, which lift the planet's belt crossings onto a pair of nodal radii; among the sampled inclinations $i_p \approx 20^\circ$ is optimal, with lower values over-stirring the inner edge and the highest value ($40^\circ$) reducing the encounter rate too far.

No single configuration is therefore singled out, and a broad range of planets reproduces the observed profile. Figure~\ref{fig:top10} compares the $\sigma_e(a)$ and $\sigma_i(a)$ profiles of the top $10$ distinct planets with the observed profile, and Table~\ref{tab:top10} lists their parameters and Monte Carlo winning probabilities.

\begin{deluxetable*}{ccccccccc}
\tablecaption{Top-$10$ distinct planet candidates. $\chi^2_\nu$ is the best-time pooled reduced $\chi^2$ over the $10$ observational bins of Equations~(\ref{eq:sigma_e_obs})-(\ref{eq:sigma_i_obs}). The band $[\chi^2_\nu/1.54,\ 1.54\,\chi^2_\nu]$ is the $1\sigma$ multiplicative seed-sampling uncertainty (noise factor $f_\sigma \approx 1.54$). $P({\rm win})$ is the Monte Carlo winning probability from $5 \times 10^4$ draws.\label{tab:top10}}
\tablehead{\colhead{Rank} & \colhead{$m_p$} & \colhead{$a_p$} & \colhead{$q_p$} & \colhead{$i_p$} & \colhead{$t$} & \colhead{$\chi^2_\nu$} & \colhead{$1\sigma$ band} & \colhead{$P({\rm win})$} \\
& \colhead{($\Mearth$)} & \colhead{(AU)} & \colhead{(AU)} & \colhead{(deg)} & \colhead{(Myr)} & & & }
\startdata
$1$  & $3.0$ & $55$  & $50$ & $2$  & $59$ & $3.02$ & $[1.96,\,4.65]$ & $0.327$ \\
$2$  & $3.5$ & $55$  & $50$ & $2$  & $58$ & $3.76$ & $[2.44,\,5.79]$ & $0.165$ \\
$3$  & $2.5$ & $55$  & $50$ & $2$  & $65$ & $3.78$ & $[2.45,\,5.82]$ & $0.159$ \\
$4$  & $1.5$ & $65$  & $42$ & $20$ & $30$ & $4.30$ & $[2.79,\,6.62]$ & $0.101$ \\
$5$  & $2.5$ & $65$  & $42$ & $20$ & $9$  & $4.97$ & $[3.23,\,7.65]$ & $0.054$ \\
$6$  & $2.0$ & $65$  & $42$ & $20$ & $13$ & $5.18$ & $[3.36,\,7.98]$ & $0.047$ \\
$7$  & $2.5$ & $60$  & $40$ & $40$ & $28$ & $6.82$ & $[4.43,\,10.50]$& $0.012$ \\
$8$  & $2.0$ & $55$  & $50$ & $2$  & $89$ & $6.97$ & $[4.53,\,10.73]$& $0.011$ \\
$9$  & $1.5$ & $65$  & $42$ & $5$  & $3$  & $7.70$ & $[5.00,\,11.86]$& $0.006$ \\
$10$ & $4.0$ & $100$ & $40$ & $5$  & $3$  & $7.73$ & $[5.02,\,11.90]$& $0.006$ \\
\enddata
\end{deluxetable*}

\subsection{Long-Duration Follow-Up}
\label{sec:nbody_longa}

Larger-$a_p$ planets deliver fewer perihelion passes per Myr, so a planet that fails to reach a good fit within $100$~Myr might still succeed given enough time. To test for such an $a_p$-time degeneracy we ran six $1$-Gyr follow-up integrations at $a_p \in \{55, 60, 65, 80, 100, 150\}$~AU at $(m_p, q_p, i_p) = (3\,\Mearth, 50~{\rm AU}, 2^\circ)$, with all other simulation choices identical to the main grid.

The time for the simulated $\sigma_e$ to reach the observed amplitude is set by the planet's stirring rate. The orbital frequency scales as $\nu_p \propto a_p^{-3/2}$ and the impulsive per-pass kick as $\Delta v \propto m_p/(b\,v_{\rm rel})$, with closest approach $b = q_p - a$ and perihelion speed $v_{\rm rel}^2 \approx GM_\odot(2/q_p - 1/a_p)$; the stirring rate $\nu_p\,\Delta v^2$ then implies a match time
\begin{equation}
\label{eq:t_first}
t_{\rm match}(a_p) \propto a_p^{3/2}\left(\frac{2}{q_p} - \frac{1}{a_p}\right)\,.
\end{equation}
Setting $t_{\rm match} = 59$~Myr at $a_p = 55$~AU from the main grid, Equation~(\ref{eq:t_first}) predicts $t_{\rm match} = 406$~Myr at $a_p = 150$~AU; the $1$-Gyr integration there reaches its first $\chi^2_\nu$ minimum at $t \approx 410$~Myr, confirming the scaling.

\begin{figure}
\centering
\includegraphics[width=\columnwidth]{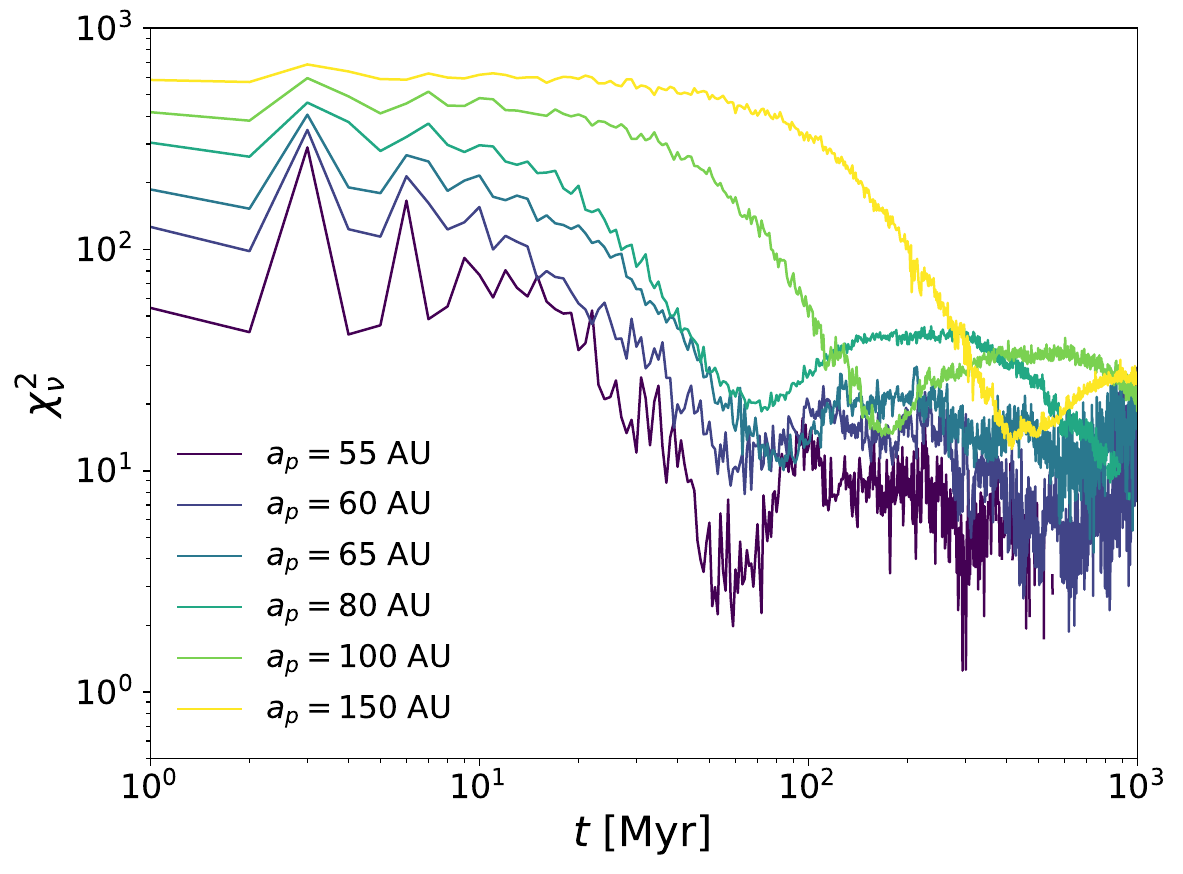}
\caption{Pooled $\chi^2_\nu$ trajectories from the $1$-Gyr follow-up integrations at $a_p \in \{55, 60, 65, 80, 100, 150\}$~AU and $(m_p, q_p, i_p) = (3\,\Mearth, 50~{\rm AU}, 2^\circ)$, shown at the $1$~Myr snapshot cadence.}
\label{fig:longa_chi2}
\end{figure}

Figure~\ref{fig:longa_chi2} shows the resulting trajectories. The match-time scaling holds at the ends of the range. Anchored at $a_p = 55$~AU, Equation~(\ref{eq:t_first}) predicts the first minimum at $a_p = 150$~AU to within a few percent ($406$ versus $410$~Myr). The depth of that minimum, however, does not follow the scaling. Only the $a_p = 55$~AU run reaches $\chi^2_\nu \approx 3$, below the qualitative-success threshold of Section~\ref{sec:nbody_stat}, while every other integration bottoms out at $\chi^2_\nu \gtrsim 10$. The longer integration therefore rules out a degeneracy between $a_p$ and integration time. The preference for $a_p \approx 55$~AU in the main grid is a genuine preference for lower-$a_p$ planets, not an artifact of the $100$~Myr baseline. The late-time decrease of $\chi^2_\nu$ in all six trajectories beyond the first minimum, as well as the increase in stochasticity, is an artifact of the formal errors growing as the outermost belt bins are depleted by close encounters; recomputing the $a_p = 55$~AU trajectory with the formal errors held at their $t = 59$~Myr values, the trajectory never drops below its first-minimum value. The $\chi^2_\nu$ oscillations at early times are associated with eccentricity and inclination oscillations that damp out by $\sim 20$~Myr, and they do not affect any of the minima.

To see why the larger-$a_p$ planets fit worse, we examine the eccentricity and inclination profiles separately. Table~\ref{tab:longa_chi2_decomp} lists, for each $a_p$, the best (lowest) reduced chi-squared reached over the $1$~Gyr integration by the eccentricity profile alone, $\chi^2_e$, and by the inclination profile alone, $\chi^2_i$, each over its five radial bins, together with the planet's orbital eccentricity $e_p$.

\begin{deluxetable}{cccc}
\tablecaption{Best achievable fits of the eccentricity profile ($\chi^2_e$) and the inclination profile ($\chi^2_i$) over the $1$~Gyr integrations, each minimized independently over time across its five radial bins, all at $(m_p, q_p, i_p) = (3\,\Mearth, 50~{\rm AU}, 2^\circ)$. \label{tab:longa_chi2_decomp}}
\tablehead{\colhead{$a_p$ (AU)} & \colhead{$e_p$} & \colhead{$\chi^2_e$} & \colhead{$\chi^2_i$}}
\startdata
$55$  & $0.091$ & $1.09$ & $2.75$   \\
$60$  & $0.167$ & $1.20$ & $4.85$   \\
$65$  & $0.231$ & $4.36$ & $4.86$   \\
$80$  & $0.375$ & $4.58$ & $52.06$  \\
$100$ & $0.500$ & $9.94$ & $126.34$ \\
$150$ & $0.667$ & $6.42$ & $102.45$ \\
\enddata
\end{deluxetable}

The eccentricity and inclination fits fail at different $a_p$. The eccentricity profile is well fit ($\chi^2_e \approx 1$) out to $a_p = 60$~AU and then worsens, reaching $\chi^2_e \approx 4$ by $a_p = 65$~AU. The inclination profile holds further, to $a_p = 65$~AU, but then fails far more severely, with $\chi^2_i$ exceeding $50$ at $a_p = 80$~AU and $100$ at the largest $a_p$. We discuss the two in turn.

We attribute the failure of the eccentricity profile to a flattening of its outward gradient as the planet's eccentricity grows. A steep gradient plausibly requires the planet's encounters with the outer belt to be slow enough for gravitational focusing to concentrate the kicks there, a condition that is progressively lost at larger $a_p$. The relative speed between the planet at perihelion and a circular particle at the outer edge, $a = 47$~AU, is
\begin{equation}
\label{eq:vrel}
\frac{v_{\rm rel}}{v_K(a)} = \sqrt{a\left(\frac{2}{q_p} - \frac{1}{a_p}\right)} - 1\,,
\end{equation}
where $v_K(a) = \sqrt{G\Msun/a}$ is the local circular speed at the particle's semimajor axis. The escape speed from the planet at the closest-approach distance $r_{\rm min} = q_p - a = 3$~AU is $v_{\rm esc} = \sqrt{2Gm_p/r_{\rm min}}$ for $m_p = 3\,\Mearth$, so the maximum gravitational focusing enhancement $1 + (v_{\rm esc}/v_{\rm rel})^2$ falls from $2.7$ at $a_p = 55$~AU to unity at $a_p = 65$~AU and beyond. Once focusing is lost the outer belt is no longer preferentially stirred and the $\sigma_e$ gradient drops below the observed one.

The inclination profile fails for a different reason. Unlike the eccentricity, the inclination has no analog of the ejection ceiling, since a particle with low $e$ but high $i$ does not become planet-crossing, so $\sigma_i$ is free to grow without bound under continued stirring. The dominant effect is geometric. The planet's vertical excursion
\begin{equation}
\label{eq:zexc}
|z|_{\rm max} = a_p \sin i_p
\end{equation}
grows from $1.9$~AU at $a_p = 55$~AU to $5.2$~AU at $a_p = 150$~AU, while the belt's vertical half-thickness is $a\,\sigma_i \approx 1.3$~AU at $a = 45$~AU. The planet therefore increasingly encounters belt particles from above or below the midplane, so the impact-parameter vector at closest approach acquires a stronger $z$-component and the kicks are deflected more out of the plane. The out-of-plane component of the planet's velocity at perihelion stays fixed at $v_{\rm peri}\sin i_p$; only $i_p$ sets the in-to-out-of-plane ratio, and $i_p = 2^\circ$ throughout. With no ceiling to remove the most strongly excited particles, $\sigma_i$ runs past the observed value, near $a_p = 80$~AU.

The giant planets are taken to be on circular orbits in these integrations (Section~\ref{sec:nbody_setup}), which removes the forced-to-free conversion, so the timing of the first minimum should not be read as a forecast for a self-consistent giant-planet history.

These $1$~Gyr integrations show that only $a_p \lesssim 60$~AU achieves a good fit; taken with the main grid, which favors $m_p \approx 2-4\,\Mearth$ and $i_p \lesssim 5^\circ$ at $q_p = 50$~AU, the viable $q_p = 50$~AU configurations are those with $a_p \approx 55-60$~AU, $m_p \approx 2-4\,\Mearth$, and $i_p \lesssim 5^\circ$, with $a_p = 55$~AU preferred at $t \approx 60$~Myr. The removal of the planet at the end of this residence time is discussed in Section~\ref{sec:discussion}.

\subsection{Outer Edge of the Cold Belt}
\label{sec:nbody_outeredge}

The same best-fit planet that reproduces the inner-belt $\sigma_e(a)$ profile makes a prediction about the cold population beyond the observed CCKB. The observed truncation at $a \approx 47$~AU \citep{2001AJ....121.2804B, 2011AJ....142..131P, 2018ApJS..236...18B, 2022ApJS..258...41B} is most cleanly defined for the dynamically cold class. The hot classicals are sparse and dispersed across the same $a$ range, while the scattering and detached populations extend smoothly to much larger $a$, so the edge as a sharp feature in $dN/da$ is specifically a property of the low-$e$, low-$i$ population that we study here. The truncation lies near Neptune's $2{:}1$ mean-motion resonance at $\sim 47.7$~AU, but \citet{2021ARA&A..59..203G} note that this coincidence has no widely accepted dynamical origin, the candidate migrating-$2{:}1$ capture-and-release mechanism producing a population at $45-48$~AU without preserving the in-situ low-$e$, low-$i$ properties of the cold class. The edge may instead be primordial, marking the outer limit of planetesimal formation or of the gas disk \citep{2008ssbn.book..275M, 2021ARA&A..59..203G}; the test below assumes that the cold belt originally extended beyond $47$~AU. \citet{2002Icar..160...32B} and \citet{2008AJ....135.1161L} earlier used $N$-body integrations to argue that a temporary or surviving outer planet could supply the truncation. Our scenario differs in that the planet is selected purely from the inner-belt $\sigma_e(a)$, $\sigma_i(a)$ fit of Section~\ref{sec:nbody_results}; the outer-edge prediction is an independent consequence.

We test this with a follow-up integration of dynamically cold ($e = i = 0$) test particles distributed uniformly in semimajor axis over $a \in [42, 100]$~AU, with the best-fit planet $(m_p, a_p, q_p, i_p) = (3\,\Mearth, 55~{\rm AU}, 50~{\rm AU}, 2^\circ)$ and the simulation otherwise identical to the main grid, run for $100$~Myr. The planet's aphelion $Q_p = 60$~AU lies inside the test-particle range, so any depletion arises from the planet's intrinsic encounter geometry rather than from an imposed boundary.

\begin{figure}
\centering
\includegraphics[width=\columnwidth]{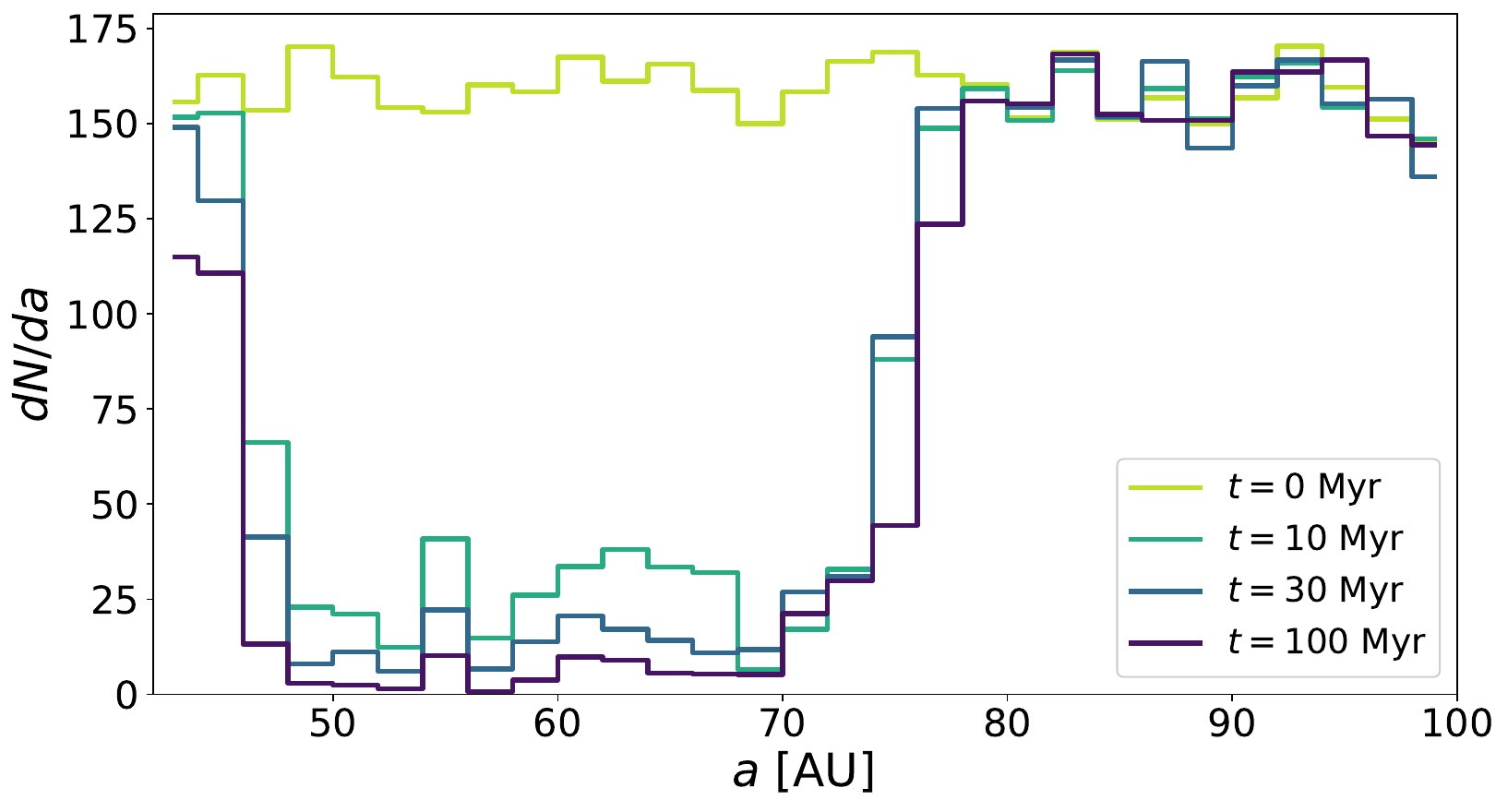}
\caption{Cold $dN/da$ ($e < 0.1$, $i < 5^\circ$) at four time snapshots in the $42-100$~AU follow-up integration of the best-fit planet ($m_p = 3\,\Mearth$, $a_p = 55$~AU, $q_p = 50$~AU, $i_p = 2^\circ$).}
\label{fig:outeredge_classes}
\end{figure}

Figure~\ref{fig:outeredge_classes} shows the cold-population $dN/da$ at $t = 0, 10, 30, 100$~Myr, with cold defined as $e < 0.1$ and $i < 5^\circ$. The planet clears the cold population from the $46-48$~AU bin outward to beyond its aphelion. By $t = 30$~Myr the cold density drops by about an order of magnitude across $a = 46-48$~AU and stays near zero from $48$~AU to $\sim 70$~AU, then recovers toward the initial level by $\sim 78$~AU. The surviving inner cold population therefore ends within the $46-48$~AU bin, near the observed outer edge of the cold belt. We did not choose the planet's parameters to place the edge there: the edge is an outcome of the fit to the inner belt, not an input to it, and its agreement with the observed edge is approximate. The same integration reproduces the dispersions of the belt: the particles that begin at $42-47$~AU reach their best fit, $\chi^2_\nu = 2.4$, at $t = 55$~Myr, comparable to $\chi^2_\nu = 3.0$ at $t = 59$~Myr in the main grid, while the bodies scattered inward from beyond $47$~AU are mostly hot (median $e \approx 0.24$ and $i \approx 8^\circ$). We ran this extended integration only for the best-fit planet. In this configuration the edge and the outward rise of $\sigma_e$ have a common cause, the planet's perihelion. Neptune's $2{:}1$ resonance plays no role; the edge location is set by the planet's $q_p = 50$~AU and its encounter geometry. The one exception within the cleared zone is a narrow survival spike at $a = 55$~AU, the planet's own semimajor axis, where particles in the $1{:}1$ co-orbital resonance are protected from close encounters. Whether such a co-orbital concentration survives to the present depends on how and when the planet leaves its orbit, which our fixed-orbit integrations do not model; no cold concentration is currently known in the sparsely sampled region beyond the $\sim 47$~AU edge, and mapping the cold population there is a task for LSST.

The location at which the cold population recovers depends on the planet's aphelion and is therefore not a fixed prediction; a planet of the same perihelion but larger eccentricity would clear the belt to a larger radius. Should LSST map the density of the cold population with sufficient completeness between $50$ and $100$~AU, the recovery location would constrain the planet's aphelion independently of the fit to the classical belt.

Two further consequences of the integration are less sensitive to the planet's parameters. About $20-40\%$ of the cold population initially within $42-47$~AU is heated out of the cold class by $t = 100$~Myr. This heated remnant overlaps the hot classicals in semimajor axis, but the well-established color and binarity dichotomies between the cold and hot classical populations \citep{2000Natur.407..979T, 2008Icar..194..758N} show that the two are largely distinct in origin, so the remnant can be at most a minor contributor to the hot classical inventory. 
The particles cleared from $48-70$~AU are driven to high eccentricity and in part ejected. Because the scattering disk (the population of scattering objects defined in Section~\ref{sec:nbody_grid}) has a dynamical lifetime short compared to the age of the solar system, the bodies scattered in this early epoch do not survive as the present scattering disk; only the longer-lived detached orbits produced in the same clearing would persist to today. A quantitative comparison to the observed scattering and detached populations requires assuming a primordial surface-density profile and is left to future work.

\section{Discussion}
\label{sec:discussion}

Sections~\ref{sec:selfstir}-\ref{sec:neptune} disfavor the standard mechanisms for setting the CCKB's velocity dispersions. Self-stirring by the present CCKB size distribution falls short by more than an order of magnitude even when its mass is concentrated into the largest bodies; hot-population stirring, even with the factor-of-a-few flux enhancement of the early migration era \citep{2025NatAs...9...75C}, falls short by an order of magnitude; primordial inclinations from the streaming instability with or without the vertical shear instability are capped at $\lesssim 0.4^\circ$; and no Neptune-migration history has been shown to reproduce the joint radial structure of $\sigma_e(a)$ and $\sigma_i(a)$: resonance sweeping can depress eccentricities interior to the $4{:}7$ resonance \citep{2014Icar..232...81M}, but no Neptune-only mechanism has been shown to produce the continued outward rise of $\sigma_e$ at flat $\sigma_i$, even in histories that match the observed dispersion level (Section~\ref{sec:neptune_nbody}). In Section~\ref{sec:nbody} we show that a range of temporarily-present planets, with $m_p \sim 1-4\,\Mearth$, $a_p \sim 50-70$~AU, perihelion just inside or just outside the cold belt, $i_p \lesssim 30^\circ$, and a residence time of order $10-100$~Myr, reproduces both the level and the radial shape of the CCKB excitation. The same configuration can also truncate the cold population near $47$~AU, the location of its observed edge (Section~\ref{sec:nbody_outeredge}), which lacks a widely accepted dynamical explanation.

The shape of the observed $\sigma_e$ profile alone points to a perihelion near $50$~AU, before any fit is performed. A particle's eccentricity cannot exceed $q_p/a - 1$ without its aphelion reaching the planet's perihelion and the particle being ejected; for $q_p = 50$~AU this ceiling falls outward from $0.18$ at the inner edge to $0.075$ at the outer edge. The observed $\sigma_e$ rises outward from $0.033$ to $0.083$, reaching the ceiling at the outer edge while remaining well below it at the inner edge, exactly the profile a perturber with perihelion near $50$~AU would impose.

The viable range of semimajor axes is in turn bounded from above by the planet's own eccentricity. At fixed $q_p$, a larger $a_p$ forces a more eccentric planet, $e_p = 1 - q_p/a_p$. The faster, less focused encounters that result flatten the $\sigma_e$ gradient beyond $a_p \approx 65$~AU, and because inclination has no ejection ceiling, $\sigma_i$ runs past the observed value beyond $a_p \approx 80$~AU (Section~\ref{sec:nbody_longa}). The lack of an inclination ceiling also bounds the planet's residence time. Left in place well beyond the epoch when the belt first matches the observed profile, the planet drives $\sigma_i$ past the observed value, and the overshoot cannot be undone. The perturber must therefore be only temporarily present, on a $\lesssim 100$~Myr timescale.

A planet in the range we identify is unremarkable by the standards of outer-solar-system phenomenology. Planets of similar mass and orbit have been invoked independently to explain other puzzling structures beyond Neptune. \citet{2002Icar..160...32B} proposed a $\sim 0.1-0.2\,\Mearth$ Mars-class object at $a \sim 56-62$~AU and $i \sim 10^\circ$ specifically to truncate the cold belt near $50$~AU, supported by $1$~Gyr $N$-body integrations, and \citet{2008AJ....135.1161L} proposed an outer planet of $0.3-0.7\,\Mearth$ now at $a \gtrsim 100$~AU, $i \sim 20^\circ-40^\circ$, with the disk truncated at $\sim 48$~AU during an earlier belt-crossing phase, and followed that planet's perturbations on the inner Kuiper belt across several orbital configurations before it settled onto its present orbit; \citet{2023AJ....166..118L} later proposed a $1.5-3\,\Mearth$ planet at $a \sim 250-500$~AU. The mass we infer ($m_p \sim 1-4\,\Mearth$) extends to larger values than those found by \citet{2002Icar..160...32B} and \citet{2008AJ....135.1161L}, consistent with the more demanding stirring required by the radial $\sigma_e$ amplitude. \citet{2022ApJ...938L..23H} argue that a temporarily-present $2\,\Mearth$ rogue planet on an orbit with $a \simeq 300$~AU and $q \simeq 40$~AU naturally populates the distant resonant and detached populations, which are largely decoupled from Neptune and long-lived and so survive to the present. The $\sim 100$~Myr lifetime they assume, based on rogue planets scattered by Neptune \citep{2006ApJ...643L.135G}, is comparable to the residence time of Section~\ref{sec:nbody_longa}, though it applies to a planet weakly coupled to Neptune (at $q \simeq 40$~AU), unlike our preferred configuration (see below). Mutual scattering among planetary embryos typically leaves a survivor with perihelion $40-70$~AU, semimajor axis below $200$~AU, and inclination below $30^\circ$ \citep{2018AJ....155...75S}, close to the range we identify. \citet{2025ApJ...978..139S} infer a $\sim 4.4 \pm 1.1\,\Mearth$ Planet X on an eccentric, moderately inclined orbit from the clustering of extreme-TNO orbital elements and the high-inclination Centaur population, with independent estimates in a similar mass range \citep{2016AJ....151...22B, 2021ApJ...910L..20B}, and \citet{2025MNRAS.543L..27S} infer a Mercury-to-Earth-mass Planet Y at $100-200$~AU from a warp in the mean plane of the distant Kuiper belt. Most of these proposals are for planets still present today on detached or distant orbits; only \citet{2006ApJ...643L.135G}, \citet{2022ApJ...938L..23H}, and \citet{2018AJ....155...75S} explicitly invoke temporarily-present planets that were later removed. A planet still present today would have had to evolve off its belt-crossing orbit, by the perihelion raising or scattering discussed below, to escape detection, as in \citet{2008AJ....135.1161L}. No single object among these proposals is required to also heat the CCKB; rather, any planet in the range of parameters identified in Section~\ref{sec:nbody_results} can potentially do so, and each of these proposals either lies in or near that range or could have passed through it during an earlier belt-crossing phase.

The planet must be removed within the $\lesssim 100$~Myr residence time established above, and it cannot occupy a similar orbit today in any case; a $3\,\Mearth$ body at $\sim 50 - 60$~AU would be brighter than Pluto, and would have been discovered long ago. The giant planets cannot remove it, as the preferred configuration is not in a Neptune-scattering orbit. Stellar flybys are similarly excluded, since the tidal impulse of a passing star grows only linearly with orbital radius, so an encounter strong enough to move the planet at $\sim 50 - 60$~AU would perturb the belt at $42-47$~AU comparably. Removal therefore requires some kind of additional massive body, such as the ejected ice giant of the five- and six-planet instability models \citep{2011ApJ...742L..22N, 2012AJ....144..117N}, and the required epoch, several tens of Myr after the belt formed, is consistent with the constraint that the instability occurred within $\sim 100$~Myr of gas dispersal \citep{2018ARA&A..56..137N}. The ejected ice giant is itself a potential belt perturber. It cannot, however, supply the missing excitation. Encounter stirring drives eccentricities and inclinations together (Sections~\ref{sec:selfstir}-\ref{sec:hotstir}), so a rogue able to imprint the belt-wide, eccentricity-only excitation presupposed by \citet{2014Icar..232...81M}, or the outer rise of $\sigma_e$ itself, would overshoot the observed $\sigma_i$. Its belt-crossing phase in the five- and six-planet models is also brief, and cold-belt retention selects against histories in which it stirred the belt appreciably \citep{2011ApJ...738...13B, 2012AJ....144..117N}.
Our simulations hold the planet on a fixed orbit and do not model how it reached that orbit or how it left; showing that the planet can do both without exciting the cold belt beyond the observed level requires self-consistent $N$-body simulations, which we leave to future work. A present-day Planet X or Planet Y candidate, if confirmed, may have had its perihelion raised out of the cold belt's range at the end of such a phase. The encounter that ends the phase could raise it directly, or could first scatter the planet onto a much wider orbit, where tides from the birth cluster or passing stars raise its perihelion \citep{2004Natur.432..598K, 2004AJ....128.2564M, 2006Icar..184...59B}. In either case its earlier belt-crossing era is precisely the epoch required to heat the CCKB.

The planet might instead still be present today, in which case it must be less massive to have escaped detection and to avoid overstirring the belt. We therefore ran $4.5$~Gyr integrations of the two competitive configurations of Section~\ref{sec:nbody_results}, varying $m_p$, $q_p$, and $i_p$ in turn, with all other simulation choices identical to the main grid. Each configuration was realized as either $16$ independent seeds of $100$ test particles or $80$ independent seeds of $20$ test particles, which pool to the same $1600$ particles used above since the test particles do not interact. Lowering the mass alone cannot provide a good fit to the data. At the belt-crossing configuration $(a_p, q_p, i_p) = (65~{\rm AU}, 42~{\rm AU}, 20^\circ)$, sampling $m_p$ from $0.05$ to $0.5\,\Mearth$, the best fit lies at $m_p = 0.15\,\Mearth$ and reaches only $\chi^2_\nu = 11$, with less massive planets falling short of the observed dispersions after $4.5$~Gyr ($\chi^2_\nu = 296$ at $0.05\,\Mearth$) and more massive ones overshooting them while eroding the belt ($\chi^2_\nu = 61$ at $0.30\,\Mearth$, with fewer than half the test particles surviving). The configuration outside the belt fails at every mass, from $\chi^2_\nu = 729$ at $0.05\,\Mearth$ to $57$ at $0.5\,\Mearth$, because the two dispersions do not grow together. At $m_p = 0.5\,\Mearth$, where $\sigma_i$ has reached the observed level, $\sigma_e$ is still less than half of its observed value, rising to only $0.036$ in the outer bin as compared to the observed $0.083$.

Varying the orbit at $m_p = 0.15\,\Mearth$ leaves one competitive configuration. We ran additional simulations with $i_p = 10^\circ$, $30^\circ$, and $40^\circ$ at $q_p = 42$~AU, and $q_p = 40$, $41$, $43$, $44$, and $45$~AU at $i_p = 20^\circ$. The three additional inclination simulations gave $\chi^2_\nu = 67$, $117$, and $163$ at $10^\circ$, $30^\circ$, and $40^\circ$. Among the perihelia only $q_p = 43$~AU improves on $q_p = 42$~AU, reaching $\chi^2_\nu = 5.7$ against $11$, while $q_p = 40$, $41$, $44$, and $45$~AU give $\chi^2_\nu = 22$, $23$, $24$, and $55$. The $q_p = 43$~AU planet fits the inclinations better than the eccentricities, $\chi^2_i = 4.2$ against $\chi^2_e = 7.2$, and its $\sigma_e$ profile rises by a factor of $1.7$ across the belt against the observed $2.5$, the shallow gradient shared by the competitive belt-crossing configurations. However, such a planet would not have escaped detection. For bulk densities of $2000-3000$~kg~m$^{-3}$ its diameter is $8300-9500$~km, and for geometric albedos of $0.1-0.2$ its apparent magnitude would be $V \simeq 16-18$ over most of its orbit, brightening to $V \simeq 14-15$ near perihelion; Makemake, by comparison, has $V \approx 17$. Searches for distant planets cover most of the sky to $V \simeq 21$ \citep{2021AJ....162..219B, 2024AJ....167..146B}, so a body this bright likely would have been cataloged long ago.

A different excitation mechanism has been proposed by \citet{2026MNRAS.547ag366L}, grainy Neptune migration driven by $\sim 10^3$ Pluto-mass bodies, in which the cold classicals reach median inclinations of $1.8-2.2^\circ$, comparable to the observed value. It has not been shown to produce the outward rise of $\sigma_e$, and we do not expect it to. Stochastic stirring by a reservoir of small bodies has a diffusion coefficient $D \propto n_{\rm per}\,m_{\rm per}^2$ that is approximately spatially uniform across the narrow $42-47$~AU annulus when the reservoir spans a much wider radial range, so the resulting $\sigma_e(a)$ is approximately flat. A single planet, by contrast, perturbs particles most strongly at the radii closest to its perihelion, imprinting a coherent radial gradient. The amplitude of the dispersions is common to any mechanism that delivers sufficient cumulative perturbation, but the radial shape discriminates between many small perturbers and one large one.

A more violent Neptune history cannot be excluded. Larger inclination excursions during the instability, particular dynamical-friction damping timescales, or multiple kick-and-damp episodes could in combination approach the observed amplitude, and sweeping of the $4{:}7$ resonance can depress eccentricities at the belt's inner edge \citep{2014Icar..232...81M}. Reproducing the level, the Rayleigh shape, and the radial gradient simultaneously through Neptune alone, however, would require, in a history of kicks, structured radial dependence in the kick amplitudes or damping prescription and phase randomization among kicks (Section~\ref{sec:neptune}), in addition to a kick history of the right total strength. A single additional planet is the more parsimonious alternative, since one object with one set of parameters produces the amplitude, the Rayleigh shape, and the radial gradient simultaneously.

Future work should develop predictions to distinguish the planet-heating scenario from stirring by a population of small bodies. One possibility is size-independence. Gravitational stirring by a massive perturber does not depend on the mass of the bodies it stirs, so $\sigma_e(a)$ and $\sigma_i(a)$ should be the same for large and small CCKBOs above the survey completeness limit, whereas self-stirring or stirring by a small-body reservoir would leave the smaller bodies more strongly excited. A second possibility concerns the wider architecture. The same planet that heats the belt also clears the cold population between $48$ and $\sim 70$~AU and drives those bodies to high eccentricity (Section~\ref{sec:nbody_outeredge}), feeding the scattering disk. If a Planet X, Planet Y, or other additional outer-solar-system body is confirmed on a detached orbit, its earlier history should then include a belt-crossing phase capable of producing the observed excitation.

\section*{Acknowledgements}

We thank David Nesvorn\'y, Konstantin Batygin, and Phil Armitage for useful discussions and comments that improved the paper. We thank the anonymous referee for insightful comments that greatly improved the quality of the manuscript. We are pleased to acknowledge that the work reported in this paper was substantially performed using the Princeton Research Computing resources at Princeton University which is a consortium of groups led by the Princeton Institute for Computational Science and Engineering (PICSciE) and Office of Information Technology's Research Computing. This work was developed with assistance from Claude (Anthropic), which contributed to the computations and text under the authors' direction.

\appendix

\section{OSI02 Rate Coefficients}
\label{app:osi02}

For completeness, we reproduce here the full expressions for the viscous-stirring and dynamical-friction rate coefficients used in Sections~\ref{sec:selfstir} and \ref{sec:hotstir}, following \citet{2002Icar..155..436O}.

\subsection{High-velocity (dispersion-dominated) forms}

The high-velocity expressions are (OSI02 Eq.~23):
\begin{align}
\avg{P_{\rm VS}}_{\rm high} &= \avg{P_{\rm VS}}'\,\ln\!\big(\Lambda_1^2+1\big)\,,\\
\avg{Q_{\rm VS}}_{\rm high} &= \avg{Q_{\rm VS}}'\,\ln\!\big(\Lambda_1^2+1\big)\,,\\
\avg{P_{\rm DF}}_{\rm high} &= \avg{P_{\rm DF}}'\,\ln\!\big(\Lambda_1^2+1\big)\,,\\
\avg{Q_{\rm DF}}_{\rm high} &= \avg{Q_{\rm DF}}'\,\ln\!\big(\Lambda_1^2+1\big)\,,
\end{align}
with coefficients (OSI02 Eq.~20), in which the tilde quantities are Hill-radius-scaled per OSI02 Eqs.~(3) and (12),
\begin{equation}
\tilde e \equiv e/h_{12}\,,\quad \tilde\imath \equiv i/h_{12}\,,\quad
\avg{\tilde e^2} \equiv \avg{\tilde e_1^2} + \avg{\tilde e_2^2}\,,\quad
\avg{\tilde\imath^2} \equiv \avg{\tilde\imath_1^2} + \avg{\tilde\imath_2^2}\,,
\end{equation}
and $\beta \equiv \avg{\tilde\imath^2}^{1/2}/\avg{\tilde e^2}^{1/2}$ is the inclination-to-eccentricity ratio:
\begin{align}
\avg{P_{\rm VS}}'&=\frac{72\,I_{\rm PVS}(\beta)}{\pi\,\avg{\tilde e^2}^{1/2}\avg{\tilde\imath^2}^{1/2}}\,,&
\avg{Q_{\rm VS}}'&=\frac{72\,I_{\rm QVS}(\beta)}{\pi\,\avg{\tilde e^2}^{1/2}\avg{\tilde\imath^2}^{1/2}}\,,\\
\avg{P_{\rm DF}}'&=\frac{576\,I_{\rm PDF}(\beta)}{\pi\,\avg{\tilde e^2}^{1/2}\avg{\tilde\imath^2}^{1/2}}\,,&
\avg{Q_{\rm DF}}'&=\frac{576\,I_{\rm QDF}(\beta)}{\pi\,\avg{\tilde e^2}^{1/2}\avg{\tilde\imath^2}^{1/2}}\,.
\end{align}
The Coulomb factor is (OSI02 Eq.~24):
\begin{equation}
\Lambda_1 \equiv \frac{1}{12}\big(\avg{\tilde e^2}+\avg{\tilde\imath^2}\big)\,\avg{\tilde\imath^2}^{1/2}\,.
\end{equation}

\subsection{Low-velocity limits}

In the low-velocity limit, OSI02 find (their Eq.~22):
\begin{align}
\avg{P_{\rm VS}}_{\rm low} &= 73\,,\\
\avg{Q_{\rm VS}}_{\rm low} &= 4\avg{\tilde\imath^2}
+0.2\,\avg{\tilde e^2}^{3/2}\,\avg{\tilde\imath^2}^{1/2}\,,\\
\avg{P_{\rm DF}}_{\rm low} &= 10\avg{\tilde e^2}\,,\\
\avg{Q_{\rm DF}}_{\rm low} &= 10\avg{\tilde\imath^2}\,.
\end{align}

\subsection{Bridging formulas}

OSI02 combine low- and high-velocity pieces using (their Eqs.~25-26):
\begin{align}
\avg{P_{\rm VS}} &= C_1\,\avg{P_{\rm VS}}_{\rm low} + \avg{P_{\rm VS}}_{\rm high}\,,\\
\avg{Q_{\rm VS}} &= C_2\,\avg{Q_{\rm VS}}_{\rm low} + \avg{Q_{\rm VS}}_{\rm high}\,,\\
\avg{P_{\rm DF}} &= C_3\,\avg{P_{\rm DF}}_{\rm low} + \avg{P_{\rm DF}}_{\rm high}\,,\\
\avg{Q_{\rm DF}} &= C_3\,\avg{Q_{\rm DF}}_{\rm low} + \avg{Q_{\rm DF}}_{\rm high}\,,
\end{align}
where the bridging coefficients are chosen so that $C_{1,2,3}\to 1$ for $\Lambda_1\ll 1$
(recovering the low-velocity limits) and $C_{1,2,3}\to 0$ for $\Lambda_1\gg 1$:
\begin{align}
C_1 &\equiv
\frac{\ln\!\Big(1 + 10\,\dfrac{\Lambda_1^2}{\avg{\tilde e^2}}\Big)}
{10\,\dfrac{\Lambda_1^2}{\avg{\tilde e^2}}}\,,\\
C_2 &\equiv
\frac{\ln\!\Big(1 + 10\,\Lambda_1^2\,\avg{\tilde e^2}^{1/2}\Big)}
{10\,\Lambda_1^2\,\avg{\tilde e^2}^{1/2}}\,,\\
C_3 &\equiv
\frac{\ln\!\Big(1 + 10\,\Lambda_1^2\Big)}
{10\,\Lambda_1^2}\,.
\end{align}

\subsection{Elliptic-integral functions}

The dimensionless functions are (OSI02 Eq.~21):
\begin{align}
I_{\rm PVS}(\beta) &=
\int_0^1
\frac{
5\Kcomp_\lambda - \dfrac{12(1-\lambda^2)}{1+3\lambda^2}\,\Ecomp_\lambda
}{
\beta + (\beta^{-1}-\beta)\lambda^2
}\,\dd\lambda\,,\\[4pt]
I_{\rm QVS}(\beta) &=
\int_0^1
\frac{
\Kcomp_\lambda - \dfrac{12\lambda^2}{1+3\lambda^2}\,\Ecomp_\lambda
}{
\beta + (\beta^{-1}-\beta)\lambda^2
}\,\dd\lambda\,,\\[4pt]
I_{\rm PDF}(\beta) &=
\int_0^1
\frac{
\dfrac{1-\lambda^2}{1+3\lambda^2}\,\Ecomp_\lambda
}{
\beta + (\beta^{-1}-\beta)\lambda^2
}\,\dd\lambda\,,\\[4pt]
I_{\rm QDF}(\beta) &=
\int_0^1
\frac{
\dfrac{\lambda^2}{1+3\lambda^2}\,\Ecomp_\lambda
}{
\beta + (\beta^{-1}-\beta)\lambda^2
}\,\dd\lambda\,,
\end{align}
where
\begin{equation}
\Kcomp_\lambda \equiv \Kcomp\!\left(\frac{\sqrt{3(1-\lambda^2)}}{2}\right)\,,\qquad
\Ecomp_\lambda \equiv \Ecomp\!\left(\frac{\sqrt{3(1-\lambda^2)}}{2}\right)
\end{equation}
are complete elliptic integrals of the first and second kinds.

\bibliography{bib}{}
\bibliographystyle{aasjournal}

\end{document}